\documentclass[journal]{IEEEtran}
\usepackage{amsmath,amsfonts,amssymb}
\usepackage{algorithmic}
\usepackage{algorithm}
\usepackage{array}
\usepackage[caption=false,font=normalsize,labelfont=sf,textfont=sf]{subfig}
\usepackage{textcomp}
\usepackage{stfloats}
\usepackage{url}
\usepackage{verbatim}
\usepackage{graphicx}
\usepackage{cite}
\usepackage{microtype}%版面紧凑
\newtheorem{thm}{Theorem}
\newtheorem{prop}{Proposition}
\newtheorem{lem}{Lemma}
\newtheorem{assum}{Assumption}
\newtheorem{rem}{Remark}

\newtheorem{cor}{Corollary}
\newtheorem{defn}{Definition}

\newif\ifextended
\extendedtrue         % arXiv 完整版改为\extendedtrue；投稿版改为 \extendedfalse

\begin{document}

\title{Singular Configuration Analysis and Rigidity Margin Acquisition for Bearing-Only Formation Tracking}

\author{Zilong Song, \IEEEmembership{Graduate Student Member, IEEE}, 
Lu Liu, \IEEEmembership{Fellow, IEEE}, 
and Gang Feng, \IEEEmembership{Fellow, IEEE}
        % <-this % stops a space
\thanks{Corresponding Author: Gang Feng.}
\thanks{All authors are with the Department of Mechanical Engineering, City University of Hong Kong, Kowloon, Hong Kong (email: zl.song@my.cityu.edu.hk; lu.liu@cityu.edu.hk; megfeng@cityu.edu.hk).}}

% The paper headers
\markboth{}%
{Shell \MakeLowercase{\textit{et al.}}: A Sample Article Using IEEEtran.cls for IEEE Journals}

% \IEEEpubid{0000--0000/00\$00.00~\copyright~2021 IEEE}
% Remember, if you use this you must call \IEEEpubidadjcol in the second
% column for its text to clear the IEEEpubid mark.

\maketitle

\begin{abstract}
Bearing rigidity, a fundamental property for bearing-only formation, can be guaranteed at almost all configurations under a generically rigid graph. 
However, it is locally lost at the remaining configurations, termed singular configurations, and arbitrarily weak nearby. 
Few studies have identified such configurations using local measurements or quantified the resulting rigidity degradation in their vicinity; consequently, steering a formation away from them to acquire sufficient rigidity remains an open problem.
In this paper, we analyze singular configurations of planar formations and formulate the rigidity margin as a key metric to be certified, acquired, and maintained.
For a class of graphs, an auxiliary orientation is introduced to derive locally verifiable geometric conditions that identify the singular configurations and quantify explicit rigidity margins for nearly singular configurations. 
Incorporating these conditions, a barrier potential integrated with dynamic funnel states is designed to synthesize a bearing-only, communication-free control law. For any initial configuration, 
it acquires a certified rigidity margin within a prescribed time and maintains it thereafter even during formation maneuvers. 
As an application of this rigidity acquisition scheme, a bearing-only control law is then developed to track leaders with unknown time-varying velocities, thereby extending existing local formation tracking results to a global setting.
The simulation results verify the effectiveness of the proposed control law. 
\end{abstract}


\section{Introduction}
\IEEEPARstart{B}{earing}-only formation control, which complements the position-, displacement-, and distance-based control schemes~\cite{OH_Auto_2015,Nguyen_TCYB_2024,Li_TCYB_2022}, relies exclusively on inter-agent bearings obtainable from onboard cameras or sensor arrays~\cite{Tron_CSM_2016,ZhaoShiyu_CSM_2019,Huang_TCYB_2024}, thereby obviating the need for both inter-agent communication and distance measurements~\cite{ZhaoShiyu_CSM_2019,Zhaoshiyu_TAC_2016}.
The foundation of this control scheme is bearing rigidity~\cite{Zhaoshiyu_TAC_2016}, a property characterizing whether inter-agent bearings can determine a unique formation configuration. 
Built on this property, bearing-only formation control has been developed for formation stabilization~\cite{Zhaoshiyu_TAC_2016,TrinhMukherjee_CDC_2017,TrinhZhaoSun_TAC_2019,Tran_TCNS_2019} and for tracking of leaders with constant velocities~\cite{ZhaoShiyu_TAC_2019,Trinh_Auto_2021,Zhaojianing_LCSS_2021,Garanayak_TCNS_2025}.

For bearing rigidity, existing methods, such as the Henneberg construction, can construct sensing graphs with generic rigidity. 
Since bearing rigidity is a property depending on both the sensing graph and the formation configuration (i.e., agents' positions), a generically rigid graph only guarantees rigidity for \textit{almost all} configurations.
The complement of these \textit{almost all} configurations, termed \textit{singular configurations}, despite being of Lebesgue measure zero, can still cause a complete loss of rigidity under generically rigid graphs (e.g. when all agents are collinear). 
More importantly, it follows from continuity that configurations sufficiently close to these singular configurations, termed \textit{nearly singular configurations}, may exhibit extremely weak rigidity. 
While persistently maintaining sufficient rigidity has been shown to be necessary for cooperative localization schemes~\cite{Schiano_ICRA_2017} and formation tracking \cite{Song_arxiv_2026}, 
limited attention has been paid to these \textit{singular} and \textit{nearly singular configurations}. 
The geometric conditions under which these configurations arise remain poorly understood. 
Although \cite{Erskine_TRO_2024} provides some preliminary results, they suffer from two limitations: 
(i) the derived conditions rely on certain centralized information, making them intractable for local verification; and more importantly, (ii) they can only identify whether a configuration is singular, failing to establish a lower bound on rigidity for \textit{nearly singular configurations}. 

As an increasing number of tasks require bearing rigidity throughout the motion, research has been extended to control strategies that maintain or acquire it.
For example, control schemes in \cite{Schiano_ICRA_2017,Presenza_LCSS_2025} 
keep the rigidity eigenvalues above prescribed thresholds by gradient descent on barrier-type potential functions defined over global states and topology. 
These approaches, however, suffer from two limitations. 
First, evaluating such potentials requires all agents' positions and communication, both of which are unavailable in the bearing-only formation settings. 
Second, since the rigidity eigenvalues vanish at singular configurations, these barrier-based mechanisms inherently require the formation to be both initialized and kept outside nearly singular regions. 
Nevertheless, in certain formation tracking tasks, approaching or even crossing singular configurations may be unavoidable (see Remark~\ref{rem:singular_maneuver}).
The control scheme in~\cite{Saharsh_RAL_2026} studies how to recover rigidity under broken topology. 
However, it accounts solely for topological requirements and cannot handle singular configurations that are more likely to occur during motion.
Although singular and nearly singular configurations compromise rigidity and lead to the failure of certain specialized formation control tasks, to the best of our knowledge, developing control schemes that steer the system away from such configurations to guarantee sufficient rigidity remains an open problem. 

The necessity of a rigidity margin is particularly critical in bearing-only formation tracking with time-varying leader velocities, which serves as the primary motivation for this work. 
Since the early results~\cite{ZhaoShiyu_TAC_2019}, bearing-only formation tracking has long been restricted to leaders with constant velocities. 
For tracking leaders of time-varying velocity, recent works~\cite{Song_arxiv_2026,Song_LCSS_2024,Song_TIE_2026} exploit the insight that the projected relative-velocity information encoded in bearing rates,  
combined with bearing rigidity, yields a rigidity-based damping mechanism that dissipates the velocity error without requiring it for feedback. 
Nevertheless, this mechanism relies on a sufficient rigidity margin throughout the motion. 
In our our previous work~\cite{Song_LCSS_2024,Song_TIE_2026}, this margin is assumed to persist, whereas~\cite{Song_arxiv_2026} confines the formation to a neighborhood of the target formation in which sufficient rigidity is guaranteed, thereby yielding only a local result. 
To the best of our knowledge, without \textit{a priori} assuming the required rigidity margin, bearing-only, communication-free formation tracking of leaders with unavailable time-varying velocities has been guaranteed only locally. Achieving a global tracking result under these conditions remains an open problem.

In summary, the above literature review reveals deficiencies of existing studies
on singular and nearly singular configurations: 
(i) locally verifiable certificates to identify singular configurations and quantify rigidity margins for nearly singular ones; and
(ii) bearing-only, communication-free control laws that steer the formation away from singular and nearly singular configurations, so as to acquire and maintain a certified rigidity margin. 
Since approaching or even crossing these configurations may be unavoidable in formation tracking, 
these gaps have confined bearing-only formation tracking of leaders with unknown time-varying velocities to local tracking results.

To address these limitations, this paper analyzes singular configurations and, on this basis, formulates the rigidity margin as a quantity to be certified, acquired, and maintained, thereby extending the guarantees for such tracking from a local result to a global one. 
The main contributions are as follows.

(i) For a class of sensing graphs, a locally verifiable geometry certificate is derived to identify singular configurations and quantify the rigidity margin (how much the rigidity remains) in their vicinity. 
This quantitative result complements the qualitative singularity analysis in~\cite{Erskine_TRO_2024}. 
Such a local certificate can be verified by using each follower's own bearing measurements, without inter-agent communication or relative-positions required by existing rigidity maintenance schemes~\cite{Schiano_ICRA_2017,Presenza_LCSS_2025}. 

(ii) A bearing-only, communication-free control scheme is developed to acquire a certified rigidity margin within a prescribed time and maintain it thereafter. 
By utilizing a barrier potential with a dynamic funnel state contracting from the worst case,
the proposed scheme accommodates all initial configurations and permits transient crossings of singular configurations before the prescribed time.
In contrast, rigidity maintenance schemes~\cite{Schiano_ICRA_2017,Presenza_LCSS_2025} require a rigidity margin at the outset and consistently keep the formation away from singular configurations, which may conflict with formation tracking tasks. 

(iii) Building on this rigidity margin acquisition scheme, 
a bearing-only, communication-free formation tracking law is further designed for MASs with leaders of unknown time-varying velocities.  
Through a switching control framework that first acquires a sufficient rigidity margin and subsequently executes formation tracking, the proposed scheme achieves global practical formation tracking. 
By contrast, the method in \cite{Song_arxiv_2026} requires starting from configurations sufficiently close to the desired one to obtain sufficient rigidity, which yields only a local formation tracking result. 

The remainder of this paper is organized as follows. 
Section~\ref{Sec:Preliminary} introduces preliminaries and formulates the problem. 
Section~\ref{Sec:rigidity_condition} establishes a locally verifiable certificate to identify singular configurations and quantify the rigidity margin.
Based on this certificate, Section~\ref{Sec:Rigidity_acquisition_and_Control} develops a control law to acquire a certified rigidity margin and subsequently achieve formation tracking. 
Section~\ref{Sec:simulation} provides numerical simulations to validate the theoretical results, 
and Section~\ref{Sec:conclusion} concludes this work.

\section{Preliminaries and Problem Statement}
\label{Sec:Preliminary}

\subsection{Graph, Configuration, and Bearings}
\label{subsec:graph}

Consider a multi-agent system comprising $n$ agents deployed in the plane. Let the index set of agents be partitioned into a set of leaders $\mathcal V_\ell = \{1, \ldots, n_\ell\}$ and a set of followers $\mathcal V_f = \{n_\ell + 1, \ldots, n\}$, with $n_f = n - n_\ell$. The position of agent $i$ is denoted by $p_i \in \mathbb R^2$. Define the aggregate configuration vector as $p = \operatorname{col}(p_1, \ldots, p_n) \in \mathbb R^{2n}$, which is partitioned as $p = \operatorname{col}(p_\ell, p_f)$, where $p_\ell \in \mathbb R^{2n_\ell}$ and $p_f \in \mathbb R^{2n_f}$ stack the positions of the leaders and followers, respectively.

The sensing topology is described by an undirected graph $\mathcal G=(\mathcal V,\mathcal E)$ with $\mathcal V=\{1,\ldots,n\}$, where an edge $\{i,j\}\in\mathcal E$ indicates that agents $i$ and $j$ can measure the bearings of each other. The neighbor set of agent $i$ is $\mathcal N_i=\{j\in\mathcal V:\{i,j\}\in\mathcal E\}$. For $\{i,j\}\in\mathcal E$, the relative position and the bearing of agent $j$ with respect to agent $i$ are defined as
\begin{equation}\label{eq:e_ij&g_ij}
e_{ij}=p_j-p_i,{\,\,\,} g_{ij}=\frac{e_{ij}}{\|e_{ij}\|}.
\end{equation}

Let $m=|\mathcal E|$. The edges are labeled by $k=1,\ldots,m$, and each edge is assigned an arbitrary but fixed orientation, written as $k=(i,j)$, for which $e_k=e_{ij}$ and $g_k=g_{ij}$. 
Let $e={\rm col}(e_1,\ldots,e_m)$ and $g={\rm col}(g_1,\ldots,g_m)\in\mathbb R^{2m}$. The incidence matrix $H\in\mathbb R^{m\times n}$ is defined by $[H]_{ki}=-1$, $[H]_{kj}=1$, and $[H]_{kl}=0$ for $l\notin\{i,j\}$, where $k=(i,j)$. Then $H\mathbf 1_n=0$, and partitioning $H=[H_\ell,H_f]$ conformably with $p={\rm col}(p_\ell,p_f)$ yields
\begin{equation}\label{eq:def_e}
e=\bar Hp=(H_\ell\otimes I_2)p_\ell+\bar H_fp_f,
\end{equation}
where $\bar H=H\otimes I_2$ and $\bar H_f=H_f\otimes I_2$.

For a bearing vector $g\in\mathbb R^2$, the orthogonal projection matrix $P_g=I_2-gg^\top$ satisfies $P_g=P_g^\top=P_g^2\succeq0$ and ${\rm null}(P_g)={\rm span}\{g\}$. For $e_{ij}\neq0$, differentiation yields
\begin{equation}\label{eq:bearing_derivative}
\nabla_{e_{ij}}\|e_{ij}\|=g_{ij},{\,\,\,}
\frac{\partial g_{ij}}{\partial e_{ij}}
=\frac{I_2}{\|e_{ij}\|}-\frac{e_{ij}e_{ij}^\top}{\|e_{ij}\|^3}
=\frac{P_{g_{ij}}}{\|e_{ij}\|},
\end{equation}
and hence $\dot g_{ij}=P_{g_{ij}}\dot e_{ij}/\|e_{ij}\|$.

\subsection{Bearing Laplacian and Bearing Rigidity}
\label{subsec:bearing_rigidity}

The bearing Laplacian $\mathcal B(p) \in \mathbb R^{2n \times 2n}$ is defined as a block matrix whose $i$-th diagonal block is given by $\sum_{j \in \mathcal N_i} P_{g_{ij}}$, and whose $(i,j)$-th block ($i \neq j$) is defined as $-P_{g_{ij}}$ if $\{i,j\} \in \mathcal E$, and $0_{2 \times 2}$ otherwise~\cite{ZhaoShiyu_Auto_2016}.
It is partitioned conformably with $p={\rm col}(p_\ell,p_f)$ as $\mathcal B=\bigl(\begin{smallmatrix}\mathcal B_{\ell\ell}&\mathcal B_{\ell f}\\ \mathcal B_{f\ell}&\mathcal B_{ff}\end{smallmatrix}\bigr)$. 
By grouping the terms associated with $(i,j)$ and $(j,i)$ and noting that $P_{g_{ji}} = P_{g_{ij}}$, it follows that for any $x = \operatorname{col}(x_1, \ldots, x_n) \in \mathbb{R}^{2n}$,
\begin{equation}\label{eq:B_quadratic_form}
x^\top\mathcal Bx=\sum\nolimits_{\{i,j\}\in\mathcal E}(x_i-x_j)^\top P_{g_{ij}}(x_i-x_j),
\end{equation}
or equivalently, $\mathcal B=\bar H^\top{\rm diag}(P_{g_k})\bar H$ with ${\rm diag}(P_{g_k})={\rm blkdiag}(P_{g_1},\ldots,P_{g_m})$. 
Consequently, $\mathcal B\succeq0$ and $\mathcal B_{ff}=\bar H_f^\top{\rm diag}(P_{g_k})\bar H_f\succeq0$.

From \cite[Lemma~1]{ZhaoShiyu_TAC_2019}, the positions of the followers are uniquely determined by the positions of the leaders and the bearings $\{g_{ij}\}_{\{i,j\}\in\mathcal E}$ if and only if $\mathcal B_{ff}\succ0$.

The bearing rigidity in~\cite{Zhaoshiyu_TAC_2016} concerns whether a formation is
uniquely determined by its bearings up to translation and scaling. For
leader--follower formations, the positions of at least two distinct leaders
exclude these trivial motions; thus, we adopt $\mathcal B_{ff}\succ0$ as
the rigidity condition, which corresponds to network localizability
in~\cite{ZhaoShiyu_Auto_2016} with the leaders as anchors and is implied by
infinitesimal bearing rigidity of the formation~\cite{ZhaoShiyu_Auto_2016}.
In this paper, the framework $(\mathcal G,p)$ is said to be rigid if $\mathcal B_{ff}(p)\succ0$.

\begin{defn}[Generically Bearing Rigid Graphs~\cite{ZhaoShiyu_CDC_2017}]
\label{def:generic_rigidity}
A graph $\mathcal{G}$ is said to be generically bearing rigid if there exists at least one configuration $p$ such that $(\mathcal{G},p)$ is rigid.
\end{defn}

Although generic bearing rigidity of the graph $\mathcal{G}$ ensures that $(\mathcal{G}, p)$ is bearing-rigid for almost all configurations $p$, the exceptional set may be inevitable during a formation maneuver (see Remark~\ref{rem:singular_maneuver}). 
Crucially, owing to continuity, the rigidity degrade severely near these configurations. Thus, qualitative rigidity alone is insufficient; a uniform positive lower bound is required to characterize the rigidity margin.

\begin{defn}[Singular Configuration and Rigidity Margin]
\label{def:singular_margin}
Let $\mathcal{G}$ be a generically rigid graph. A configuration $p$ is said to be a singular configuration if the rigidity of the framework $(\mathcal{G}, p)$ is locally lost, i.e., $\lambda_{\min}(\mathcal{B}_{ff}(p)) = 0$.  
A constant $\underline\lambda>0$ is referred to as the rigidity margin over a configuration set $\mathcal P$ if $\lambda_{\min}(\mathcal B_{ff}(p))\ge\underline\lambda$ for all $p\in\mathcal P$.
\end{defn}

\subsection{Problem Formulation}
\label{subsec:problem_formulation}

In the considered MAS, the leaders move with a time-varying velocity $v_r(t)\in\mathbb R^2$ that is unknown to all followers, and the followers are governed by
\begin{equation}\label{eq:dym}
\begin{aligned}
\dot p_i=v_i,\quad \dot v_i=u_i, \quad  i\in\mathcal V_f,
\end{aligned}
\end{equation}
where $v_i\in\mathbb R^2$ and $u_i\in\mathbb R^2$ are the velocity and control input of follower $i$, respectively. 
Let $v_f={\rm col}(v_i)_{i\in\mathcal V_f}$ and $u_f={\rm col}(u_i)_{i\in\mathcal V_f}$.

Given the feasible desired bearings $\{g_{ij}^*\}_{\{i,j\}\in\mathcal{E}}$, the target configuration is defined as $p^* = \text{col}(p_\ell, p_f^*)$ satisfying $g_{ij}(p^*) = g_{ij}^*$ for all $(i,j) \in \mathcal{E}$. Accordingly, the position and velocity errors are defined as $\tilde{p}_f = p_f - p_f^*$ and $\tilde{v}_f = v_f - \mathbf{1}_{n_f} \otimes v_r$, respectively. Since bearings are invariant under translations, one has $\dot p_f^*=\mathbf 1_{n_f}\otimes v_r$; hence, $\dot{\tilde p}_f=\tilde v_f$, and
$e^*=\bar H p^*$ is constant.
\begin{assum}
\label{assum:acc-bound}
The leaders' velocity $v_r$ is continuously differentiable, and there exist an unknown constant $v_{\max}>0$ and a known constant $\delta_a\ge0$ such that $\|v_r(t)\|\le v_{\max}$ and $\|\dot v_r(t)\|\le\delta_a$ for all $t\ge0$.
\end{assum}
\begin{assum}[No Collision]
\label{assum:separation}
For each initial condition under consideration, there exists a constant $\underline e>0$ such that the closed-loop trajectories satisfy $\|e_{ij}(t)\|\ge\underline e$ for $(i,j)\in\mathcal E$ throughout their intervals of existence. 
\end{assum}

\begin{rem}
\label{rem:collision}
Since bearings are undefined at collisions, Assumption~\ref{assum:separation} is
standard in bearing-only formation control (see, e.g., \cite{Zhaoshiyu_TAC_2016,TrinhMukherjee_CDC_2017,TrinhZhaoSun_TAC_2019,Tran_TCNS_2019,ZhaoShiyu_TAC_2019,Trinh_Auto_2021,Zhaojianing_LCSS_2021,Garanayak_TCNS_2025,Li_TCYB_2021,LiXiaolei_TCYB_2022}).
Accordingly, the claims regarding \textit{(almost) global stability} and \textit{for all initial conditions} in these works refer to all initial conditions under which Assumption~\ref{assum:separation} holds. This is a convention also adopted in this paper. 
Integrating dedicated collision-avoidance mechanisms~\cite{Song_TIE_2026,Tron_CDC_2016} is left for our future work. 
\end{rem}

\textit{Problem Statement}: We consider a bearing-only planar MAS without inter-agent communication, in which the leaders move with time-varying velocities. 
Each follower $i$ \eqref{eq:dym} has access only to the bearing measurements $\{g_{ij},\dot g_{ij}\}_{j\in\mathcal N_i}$ and its own velocity, whereas relative positions and leaders' states are entirely unavailable. 

For such a MAS, this paper aims to design a distributed communication-free control law such that, under the stated assumptions, for every initial condition, the following objectives are achieved: 

(i) \textit{Rigidity Margin Acquisition and Maintenance}:  The rigidity eigenvalue $\lambda_{\min}(\mathcal B_{ff})$ is guaranteed to be lower-bounded by a certified rigidity margin within a prescribed time and maintained thereafter; and

(ii) \textit{Practical Formation Tracking}: Under the guaranteed rigidity margin, practical formation tracking is achieved, i.e., $\tilde v_f(t) \to 0$ as $t \to \infty$, while the position error $\tilde p_f(t)$ converges to a neighborhood of zero whose bound can be made as small as desired by increasing the control gain.

\section{Rigidity Margin and Singular Configurations}
\label{Sec:rigidity_condition}

\begin{defn}[Henneberg-Type Construction]
\label{def:graph_construction}
An undirected graph $\mathcal G=(\mathcal V,\mathcal E)$, associated with a vertex-introduction order $\sqsubset$, is considered to be admissibly constructed if it can be obtained from a leader seed (i.e., a minimally bearing rigid graph on $\mathcal V_\ell$, with $\sqsubset$ initialized as an arbitrary strict total order on $\mathcal V_\ell$), through a finite sequence of the following two operations:

\textit{(i) Vertex Addition: }
Introduce a new follower $i$, choose two distinct existing vertices $j,k\in \mathcal V$ and add the edges $\{{i},j\}$ and $\{{i},k\}$. Update the order by placing ${i}$ at the end of the order $\sqsubset$; that is, set $x\sqsubset {i}$ for every existing vertex $x\in \mathcal V$.

\textit{(ii) Edge Splitting:} 
Choose an edge $\{a,b\}\in \mathcal E$ where $a$ is a follower and $b\sqsubset a$, and a third vertex $c\in \mathcal V\setminus\{a,b\}$ with $c\sqsubset a$. 
Delete the edge $\{a,b\}$, introduce a new follower ${i}$, and add the edges $\{{i},a\}$, $\{{i},b\}$ and $\{{i},c\}$. Update the order by inserting ${i}$ immediately before $a$, such that $x\sqsubset {i} \sqsubset a$ holds for all existing vertices $x$ with $x\sqsubset a$.
\end{defn}

\begin{lem}[Auxiliary Orientation]\label{lem:existing_of_2-out_degree}
Let $\mathcal G$, associated with order $\sqsubset$, be admissibly constructed according to Definition~\ref{def:graph_construction}. Then there exists an auxiliary orientation of the edges of $\mathcal G$ such that, in the resulting auxiliary directed graph, (i) every follower $i$ has exactly two out-neighbors, which are precisely its $\sqsubset$-earlier neighbors, i.e., its neighbors $j$ with $j\sqsubset i$, and (ii) there is no directed cycle.
\end{lem}

\textit{Proof: }
See Appendix \ref{Appendix:proof_2-out_degree}.

In this auxiliary directed graph, every follower $i\in\mathcal V_f$ has exactly two $\sqsubset$-earlier neighbors, whose set is denoted by $\mathcal N_i^-=\{i_1,i_2\}$. 
Let $A \in \mathbb{R}^{n_f \times n_f}$ be the adjacency matrix of the auxiliary directed graph whose rows and columns are indexed by $\mathcal{V}_f$ in accordance with $p_f$, with its $(i,j)$-th entry defined as $1$ if $j \in \mathcal{N}_i^-$ and $0$ otherwise. 
Since $[A^r]_{ij}$ represents the number of directed walks of length $r$ from $i$ to $j$ in this subgraph, 
and any walk of length $r = n_f$ contains a repeated vertex (hence a directed cycle), it follows that $A^{n_f} = 0$.

To quantify the noncollinearity of follower $i$ and its $\sqsubset$-earlier neighbors, we define
\begin{equation}\label{eq:h_i}
h_i=1-(g_{ii_1}^\top g_{ii_2})^2\in[0,1], \quad i_1,i_2\in \mathcal N_i^-.
\end{equation}

Let $J=\bigl(\begin{smallmatrix}0&-1\\ 1&0\end{smallmatrix}\bigr)\in\mathbb R^{2\times2}$ be the rotation matrix. 
For $g\in\mathbb R^2$, let $g^\perp=Jg$, which satisfies $(g^\perp)^\top\tilde g^\perp=g^\top\tilde g$ for all $g,\tilde g\in\mathbb R^2$.
With $Q_i=[\,g_{ii_1}^\perp\ \ g_{ii_2}^\perp\,]^\top$, it follows that the matrix $Q_i Q_i^\top$ has eigenvalues $1 \pm \sqrt{1 - h_i}$ and determinant $\det(Q_i Q_i^\top) = h_i$. 
Following the construction in Definition~\ref{def:graph_construction}, $\mathcal G$ has exactly $2n_f$ edges incident to the followers. 
Consequently, for any $x_f={\rm col}(x_i)_{i\in\mathcal V_f}\in\mathbb R^{2n_f}$, setting $x_j=0$ for $j\in\mathcal V_\ell$ in \eqref{eq:B_quadratic_form} yields
\begin{equation}\label{eq:follower_quadratic_bound}
\begin{aligned}
x_f^\top\mathcal B_{ff}x_f
&=\sum\nolimits_{i\in\mathcal V_f}\sum\nolimits_{j\in\mathcal N_i^-}(x_i-x_j)^\top P_{g_{ij}}(x_i-x_j)\\
&=\sum\nolimits_{i\in\mathcal V_f}\Bigl\|Q_ix_i-\begin{bmatrix}(g_{ii_1}^\perp)^\top x_{i_1}\\ (g_{ii_2}^\perp)^\top x_{i_2}\end{bmatrix}\Bigr\|^2,
\end{aligned}
\end{equation}
where the last equality follows from $P_g=g^\perp(g^\perp)^\top$.

\begin{thm}[Rigidity Margin Bound]
\label{thm:quantitative-rigidity-bound}
Let $\mathcal G=(\mathcal V,\mathcal E)$ be admissibly constructed in accordance with Definition~\ref{def:graph_construction}, 
and let $\underline{h}_i \in (0, 1]$ be constants for all followers $i \in \mathcal{V}_f$. 
Suppose that Assumption~\ref{assum:separation} holds and $h_i \ge \underline{h}_i$ for all followers $i \in \mathcal{V}_f$. 
Then, $\lambda_{\min}(\mathcal{B}_{ff}) \ge \underline{\lambda}$, where
\begin{equation}\label{eq:rigidity_certificate}
\begin{aligned}
\underline\lambda&=\bigl\|(I_{n_f}-M)^{-1}S\bigr\|^{-2}>0,\\
M&={\rm diag}\bigl(\underline h_i^{-1/2}\bigr)A,\\
S&={\rm diag}\bigl((1-\sqrt{1-\underline h_i})^{-1/2}\bigr).
\end{aligned}
\end{equation}
\end{thm}

\textit{Proof: }
Let $x_f \in \mathbb{R}^{2n_f}$ be arbitrary and set $x_j = 0$ for $j \in \mathcal{V}_\ell$. 
For each $i \in \mathcal{V}_f$, let $y_i$ denote the vector inside the $i$-th norm in \eqref{eq:follower_quadratic_bound}, 
such that $x_f^\top\mathcal B_{ff}x_f=\sum_{i\in\mathcal V_f}\Vert y_i\Vert^2$.
Fixing $i \in \mathcal{V}_f$, since $\det(Q_i Q_i^\top) = h_i \ge \underline{h}_i > 0$, the matrix $Q_i$ is nonsingular.
By the definition of $y_i$, we obtain $x_i=Q_i^{-1}y_i+Q_i^{-1}{\rm col}((g_{ii_1}^\perp)^\top x_{i_1},(g_{ii_2}^\perp)^\top x_{i_2})$. 
We bound the two terms on the right-hand side separately. 
First, note that $\Vert{}Q_i^{-1}\Vert{}^2 = \lambda_{\min}^{-1}(Q_i Q_i^\top) = (1 - \sqrt{1 - h_i})^{-1}\le(1 - \sqrt{1 - \underline{h}_i})^{-1}$.
Second, since the squared norms of the two columns of $Q_i^{-1}$ correspond to the diagonal entries of $Q_i^{-\top} Q_i^{-1} = (Q_i Q_i^\top)^{-1}$ which are both equal to $1/h_i$, invoking the triangle inequality yields, for any $a, b \in \mathbb{R}$,
$\bigl\Vert{}Q_i^{-1} \operatorname{col}(a, b)\bigr\Vert{} \le h_i^{-1/2}(\vert{}a\vert{} + \vert{}b\vert{}) \le \underline{h}_i^{-1/2}(\vert{}a\vert{} + \vert{}b\vert{})$.
Combining these two bounds with the inequality $|(g_{ij}^\perp)^\top x_j|\le\|x_j\|$, $j\in\mathcal N_i^-$, one has
\begin{equation*}
\|x_i\|\le\bigl(1-\sqrt{1-\underline h_i}\bigr)^{-1/2}\|y_i\|+\underline h_i^{-1/2}\bigl(\|x_{i_1}\|+\|x_{i_2}\|\bigr).
\end{equation*}

Since $x_j = 0$ for $j \in \mathcal{V}_\ell$, the sum $\Vert{}x_{i_1}\Vert{} + \Vert{}x_{i_2}\Vert{}$ corresponds to the $i$th entry of $Az$, where $z := \operatorname{col}(\Vert{}x_i\Vert{})$. Letting $w = \operatorname{col}(\Vert{}y_i\Vert{})$ and collecting these inequalities over $i \in \mathcal{V}_f$, we obtain $z \le Sw + Mz$, where inequalities between vectors and matrices are understood componentwise. Since $0 \le M \le (\max_{j \in \mathcal{V}_f} \underline{h}_j^{-1/2}) A$ and $A^{n_f} = 0$, it follows that $M^{n_f} = 0$, which ensures that $(I_{n_f} - M)^{-1} = \sum_{r=0}^{n_f-1} M^r$ is well-defined and has nonnegative entries. Hence, multiplying both sides of $(I_{n_f} - M)z \le Sw$ by $(I_{n_f} - M)^{-1}$ yields $0\le z \le (I_{n_f} - M)^{-1} Sw$, which, together with $\Vert x_f\Vert=\Vert z\Vert$ and $\Vert w\Vert^2=x_f^\top\mathcal B_{ff}x_f$, gives
\begin{equation*}
\begin{aligned}
\|x_f\|&\le\bigl\|(I_{n_f}-M)^{-1}Sw\bigr\|\le\bigl\|(I_{n_f}-M)^{-1}S\bigr\|\,\|w\|\\
&=\underline\lambda^{-1/2}\bigl(x_f^\top\mathcal B_{ff}x_f\bigr)^{1/2},
\end{aligned}
\end{equation*}
which implies that $x_f^\top \mathcal{B}_{ff} x_f \ge \underline{\lambda} \Vert{}x_f\Vert{}^2$. Since $x_f$ is arbitrary, it follows that $\lambda_{\min}(\mathcal{B}_{ff}) \ge \underline{\lambda}$. Finally, since $(I_{n_f} - M)^{-1} S$ is nonsingular, one has $0 < \Vert{}(I_{n_f} - M)^{-1} S\Vert{} < \infty$, thereby guaranteeing that $\underline{\lambda} > 0$.
\hfill $\blacksquare$

Theorem~\ref{thm:quantitative-rigidity-bound} quantifies the rigidity margin of graphs admissibly constructed from Definition~\ref{def:graph_construction} in terms of the noncollinearity of each follower with its two $\sqsubset$-earlier neighbors. 
Building on this result, we characterize the singular configurations below.

\begin{cor}[Singular Configuration Characterization]
\label{cor:rigidity-characterization}
Let $\mathcal G=(\mathcal V,\mathcal E)$ be admissibly constructed according to Definition~\ref{def:graph_construction}. Under Assumption~\ref{assum:separation}, a configuration $p$ is singular (i.e., $\lambda_{\min}(\mathcal B_{ff}(p))=0$) if and only if at least one follower is collinear with its two $\sqsubset$-earlier neighbors. 
\end{cor}

\textit{Proof:}
\textit{Sufficiency}: Suppose that at $p$, some follower $i\in\mathcal V_f$ is collinear with its two $\sqsubset$-earlier neighbors. Then $\det(Q_iQ_i^\top)=h_i(p)=0$, which implies $\det Q_i=0$. 
By \eqref{eq:follower_quadratic_bound}, $x_f^\top\mathcal B_{ff}x_f=\|Rx_f\|^2$ holds for all $x_f\in\mathbb R^{2n_f}$, where $R\in\mathbb R^{2n_f\times2n_f}$ is the matrix such that the $j$-th block row of $Rx_f$, $j\in\mathcal V_f$, is the vector inside the $j$-th norm in \eqref{eq:follower_quadratic_bound}. Then, it follows that $\mathcal B_{ff}=R^\top R$. Moreover, since $k\sqsubset j$ for all $j\in\mathcal V_f$ and $k\in\mathcal N_j^-$, ordering the follower blocks according to $\sqsubset$ renders $R$ block lower triangular with diagonal blocks $Q_j$ ($j\in\mathcal V_f$). Then, one obtains $\det R=\prod_{j\in\mathcal V_f}\det Q_j=0$. Consequently, $\mathcal B_{ff}(p)=R^\top R$ is singular, which, together with $\mathcal B_{ff}\succeq0$, yields $\lambda_{\min}(\mathcal B_{ff}(p))=0$, i.e., $p$ is singular.

\textit{Necessity}: Let $p$ be singular, and suppose for the sake of contradiction that no follower is collinear with its two $\sqsubset$-earlier neighbors. Then $h_i(p)\in(0,1]$ for all $i\in\mathcal V_f$. 
Invoking Theorem~\ref{thm:quantitative-rigidity-bound} with $\underline h_i=h_i(p)$ yields $\lambda_{\min}(\mathcal B_{ff}(p))\ge\underline\lambda>0$, which contradicts the singularity of $p$.
\hfill $\blacksquare$

Note that Theorem~\ref{thm:quantitative-rigidity-bound} and Corollary~\ref{cor:rigidity-characterization} build upon the graph constructed in Definition~\ref{def:graph_construction}.
Since this construction follows a Henneberg-type procedure and the leader seed is initially minimally bearing-rigid, the resulting graph is minimally bearing-rigid, i.e., it contains the minimal edge cardinality required for generic rigidity. Thus, it can serve as a backbone to generate more general graphs according to practical requirements.

\begin{defn}[Certificate Subgraph]
\label{def:certificate_subgraph}
Let $\mathcal{G}^{\mathrm{s}} = (\mathcal{V}, \mathcal{E}^{\mathrm{s}})$ be an undirected graph constructed as in Definition~\ref{def:graph_construction}, and let $\mathcal G=(\mathcal V,\mathcal E)$ be obtained from $\mathcal G^{\rm s}$ by adding edges, i.e., $\mathcal E^{\rm s}\subseteq\mathcal E$. Then $\mathcal G^{\rm s}$ can be viewed as a certificate subgraph of $\mathcal G$.
\end{defn}

For any graph $\mathcal G=(\mathcal V,\mathcal E)$ containing a certificate subgraph $\mathcal G^{\rm s}=(\mathcal V,\mathcal E^{\rm s})$, let $\mathcal B^{\rm s}_{ff}$ denote the follower block of the bearing Laplacian of $\mathcal G^{\rm s}$. The following corollary extends Theorem~\ref{thm:quantitative-rigidity-bound} to a more general graph $\mathcal G$.

\begin{cor}[Rigidity Margin Bound via a Certificate Subgraph]
\label{cor:certificate-rigidity-bound}
Let $\mathcal G^{\rm s}$ be a certificate subgraph of $\mathcal G=(\mathcal V,\mathcal E)$. Under Assumption~\ref{assum:separation}, if $h_i\ge\underline h_i$ for all followers with constants $\underline h_i\in(0,1]$, then $\lambda_{\min}(\mathcal B_{ff})\ge\lambda_{\min}(\mathcal B^{\rm s}_{ff})\ge\underline\lambda$. 
\end{cor}

\textit{Proof:}
Let $x_f \in \mathbb{R}^{2n_f}$ be arbitrary, and let $x_j = 0$ for all $j \in \mathcal{V}_\ell$. By $\mathcal{E}^{\rm s} \subseteq \mathcal{E}$ and $P_{g_{ij}} \succeq 0$, applying \eqref{eq:B_quadratic_form} to both $\mathcal{G}$ and $\mathcal{G}^{\rm s}$ yields $x_f^\top\mathcal B_{ff}x_f
=\sum\nolimits_{\{i,j\}\in\mathcal E}(x_i-x_j)^\top P_{g_{ij}}(x_i-x_j)\ge\sum\nolimits_{\{i,j\}\in\mathcal E^{\rm s}}(x_i-x_j)^\top P_{g_{ij}}(x_i-x_j)=x_f^\top\mathcal B^{\rm s}_{ff}x_f $.
Minimizing both sides over $\|x_f\|=1$ yields $\lambda_{\min}(\mathcal B_{ff})\ge\lambda_{\min}(\mathcal B^{\rm s}_{ff})$. Then, applying Theorem~\ref{thm:quantitative-rigidity-bound} to $\mathcal G^{\rm s}$  leads to $\lambda_{\min}(\mathcal B^{\rm s}_{ff})\ge\underline\lambda$. \hfill $\blacksquare$

\section{Rigidity Margin Acquisition and Formation Tracking}
\label{Sec:Rigidity_acquisition_and_Control}

Section~\ref{Sec:rigidity_condition} demonstrates that, for a sensing graph containing a certificate subgraph, the rigidity eigenvalue $\lambda_{\min}(\mathcal{B}_{ff})$ is lower-bounded by the rigidity margin $\underline\lambda$ given in \eqref{eq:rigidity_certificate}, provided that each follower satisfies a prescribed geometry condition. 
In this section, we design a bearing-only, communication-free control law that achieves such a margin within a prescribed time from any initial configuration and maintains it throughout the system evolution,
even in the presence of leaders with time-varying velocities.
Building upon this rigidity margin and incorporating a maintenance mechanism, we propose a bearing-only, communication-free tracking law for formations moving with time-varying velocities. 

In this section, we consider a sensing graph $\mathcal G=(\mathcal V,\mathcal E)$ that contains a certificate subgraph $\mathcal G^{\rm s}=(\mathcal V,\mathcal E^{\rm s})$ as defined in Definition~\ref{def:certificate_subgraph}. 
For each $i\in\mathcal V$, $\mathcal N_i^{\rm s}=\{j\in\mathcal V:\{i,j\}\in\mathcal E^{\rm s}\}$ denotes the neighbor set of agent $i$ in $\mathcal G^{\rm s}$. 

In addition, to accomplish the rigidity maintenance and formation tracking objectives, the target formation is required to satisfy the following condition. 

\begin{assum}[Rigidity of Target Configuration]
\label{assum:positive-definite}
The matrix $\mathcal B^{\rm s}_{ff}$ evaluated at the target configuration $p^*$ is positive-definite, i.e., $\mathcal B^{\rm s(*)}_{ff} := \mathcal B^{\rm s}_{ff}(p^*) \succ 0$.
\end{assum}

Note that this assumption is imposed on the rigidity of the target configuration rather than the dynamic evolution process. This serves a dual purpose: (i) to guarantee the uniqueness of the target configuration by Corollary~\ref{cor:certificate-rigidity-bound} and \cite[Lemma~1]{ZhaoShiyu_TAC_2019}; and (ii) to avoid potential conflicts between the rigidity acquisition and the formation tracking objectives.

\subsection{From Bearing Cones to a Rigidity Margin}
\label{Sec:4_1}
Let $\angle(x,y)=\arccos(x^\top y)\in[0,\pi]$ denote the angle between unit vectors $x,y\in\mathbb R^2$. 
For each follower $i\in\mathcal V_f$, $\theta_i=\angle(g_{ii_1},g_{ii_2})$ is the angle at $p_i$ subtended by its $\sqsubset$-earlier neighbors $i_1$ and $i_2$, such that $h_i=\sin^2\theta_i$, and $\theta_i^*=\angle(g_{ii_1}^*,g_{ii_2}^*)$ and $h_i^*=\sin^2\theta_i^*$ denote the corresponding desired values. 
For prescribed thresholds $\underline h_i\in(0,h_i^*)$, $i\in\mathcal V_f$, define $\underline\theta_i=\arcsin\sqrt{\underline h_i}\in(0,\pi/2)$, such that $h_i>\underline h_i$ if and only if $\underline\theta_i<\theta_i<\pi-\underline\theta_i$; in particular, $\underline\theta_i<\theta_i^*<\pi-\underline\theta_i$. 
For $i\in\mathcal V_f$, let $\mathcal E_i^-=\{\{i,i_1\},\{i,i_2\}\}$ denote the set of the two edges connecting follower $i$ to its $\sqsubset$-earlier neighbors. For each follower $i\in\mathcal V_f$, choose parameters $\underline c_k\in(0,1)$ for $k\in\mathcal E_i^-$ such that
\begin{equation}\label{eq:compat_budget}
\sum\nolimits_{k\in\mathcal E_i^-}\arccos\underline c_k<\min\{\theta_i^*-\underline\theta_i,\,\pi-\underline\theta_i-\theta_i^*\}
\end{equation}
is satisfied. Then, the following lemma is established. 
\begin{lem}
\label{lem:cone_to_certificate}
Suppose that Assumption~\ref{assum:separation} holds and that the parameters $\underline c_k$ satisfy \eqref{eq:compat_budget}. If
\begin{equation}\label{eq:cone_condition}
g_k^\top g_k^*>\underline c_k,\quad \forall k\in\mathcal E^{\rm s},
\end{equation}
then $h_i>\underline h_i$ for all followers $i\in\mathcal V_f$, and consequently $\lambda_{\min}(\mathcal B_{ff})\ge\underline\lambda$.
\end{lem}

\textit{Proof:}
For $i\in\mathcal V_f$, applying \eqref{eq:cone_condition} to the edges $\{i,i_1\}$ and $\{i,i_2\}$ yields $\angle(g_{ii_1},g_{ii_1}^*)<\arccos\underline c_{ii_1}$ and $\angle(g_{ii_2},g_{ii_2}^*)<\arccos\underline c_{ii_2}$. Invoking the triangle inequality for the angle metric alongside \eqref{eq:compat_budget}, we obtain $|\theta_i-\theta_i^*|\le\angle(g_{ii_1},g_{ii_1}^*)+\angle(g_{ii_2},g_{ii_2}^*)<\arccos\underline c_{ii_1}+\arccos\underline c_{ii_2}<\min\{\theta_i^*-\underline\theta_i,\,\pi-\underline\theta_i-\theta_i^*\}$. This implies $\underline\theta_i<\theta_i<\pi-\underline\theta_i$, which directly leads to $h_i>\underline h_i$. 
Since $i\in\mathcal V_f$ is chosen arbitrarily, it follows from Theorem~\ref{thm:quantitative-rigidity-bound} and Corollary~\ref{cor:certificate-rigidity-bound} that $\lambda_{\min}(\mathcal B_{ff})\ge\underline\lambda$. \hfill $\blacksquare$

\subsection{Prescribed-Time Acquisition of a Rigidity Margin}
\label{subsec:rigidity_acquisition}

For each edge $k\in\mathcal E^{\rm s}$, we design a barrier potential as
\begin{equation}\label{eq:funnel_potential}
\psi_k(e_k,\chi_k)=\kappa_k\|e_k\|(1-g_k^\top g_k^*)\Bigl(\frac{1-\chi_k}{g_k^\top g_k^*-\chi_k}\Bigr)^{q},
\end{equation}
where $\kappa_k>0$ is a constant gain,  $q>1$, and $\chi_k(t)$ is the funnel state governed by
\begin{equation}\label{eq:funnel_ode}
\begin{aligned}
&\dot\chi_k=\varpi_k(t)(1-\chi_k),\quad \chi_k(0)=\chi_0,\\
&\varpi_k(t)=\begin{cases}6\ln\bigl(\frac{1-\chi_0}{1-\underline c_k}\bigr)\frac{t(T_{\rm R}-t)}{T_{\rm R}^3},&0\le t\le T_{\rm R},\\ 0,&t>T_{\rm R},\end{cases}
\end{aligned}
\end{equation}
with $\chi_0<-1$ and $T_{\rm R}>0$ being design parameters, and with $\underline c_k$ satisfying \eqref{eq:compat_budget}. 

From \eqref{eq:bearing_derivative} and the symmetry of $P_{g_k}$, one has $\nabla_{e_k}(g_k^\top g_k^*)=(\partial g_k/\partial e_k)^\top g_k^*=P_{g_k}g_k^*/\|e_k\|$. By the product and chain rules, the gradient of $\psi_k$ with respect to $e_k$ is given by
\begin{equation}\label{eq:psi_gradient}
\begin{aligned}
\nabla_{e_k}\psi_k
={}&\kappa_k(1-\chi_k)^q\Bigl[\frac{1-g_k^\top g_k^*}{(g_k^\top g_k^*-\chi_k)^q}\,\nabla_{e_k}\|e_k\|\\
&\qquad-\frac{\|e_k\|}{(g_k^\top g_k^*-\chi_k)^q}\,\nabla_{e_k}(g_k^\top g_k^*)\\
&\qquad-\frac{q\|e_k\|(1-g_k^\top g_k^*)}{(g_k^\top g_k^*-\chi_k)^{q+1}}\,\nabla_{e_k}(g_k^\top g_k^*)\Bigr]\\
={}&\kappa_k\Bigl(\frac{1-\chi_k}{g_k^\top g_k^*-\chi_k}\Bigr)^{q}\Bigl[(1-g_k^\top g_k^*)\,g_k\\
&\qquad-\Bigl(1+\frac{q(1-g_k^\top g_k^*)}{g_k^\top g_k^*-\chi_k}\Bigr)P_{g_k}g_k^*\Bigr]\\
={}&\kappa_k\varsigma_k^{-q}\Bigl[(1-g_k^\top g_k^*)g_k-\Bigl(1+q\frac{1-\varsigma_k}{\varsigma_k}\Bigr)P_{g_k}g_k^*\Bigr],
\end{aligned}
\end{equation}
where $\varsigma_k=\tfrac{g_k^\top g_k^*-\chi_k}{1-\chi_k}$ denotes the relative clearance of $g_k^\top g_k^*$ above the funnel. We note that, although $\psi_k$ involves the unavailable distance $\|e_k\|$, its gradient \eqref{eq:psi_gradient} depends solely on $g_k$ and the funnel state $\chi_k(t)$; hence, $\nabla_{e_k}\psi_k$ is bearing-only.

Leveraging the gradient \eqref{eq:psi_gradient}, 
together with the funnel state dynamics \eqref{eq:funnel_ode}, 
the bearing-only rigidity margin acquisition control law for follower $i$ is designed as
\begin{subequations}\label{eq:phaseA_control}
\begin{align}
&u_i=k_1\dot\xi_i-k_2(v_i-k_1\xi_i),\label{eq:phaseA_u}\\
&\xi_i=\sum\nolimits_{j\in\mathcal N_i}(g_{ij}-g_{ij}^{*})+\sum\nolimits_{j\in\mathcal N_i^{\rm s}}\nabla_{e_{ij}}\psi_{ij},\label{eq:r_a_i}
\end{align}
\end{subequations}
where $k_1>0$ and $k_2>0$ are constant gains. Note that \eqref{eq:phaseA_control} utilizes only $\{g_{ij},\dot g_{ij}\}_{j\in\mathcal N_i}$, $\chi_k(t)$, $\dot\chi_k(t)$ and the follower's own velocity $v_i$, thereby achieving a bearing-only and communication-free control protocol. 

Let $\chi = \operatorname{col}_{k\in\mathcal{E}^{\mathrm{s}}}(\chi_k)$. In conjunction with Assumption~\ref{assum:separation}, we construct the augmented state $x = \operatorname{col}(\tilde{p}_f, \tilde{v}_f, \chi)$ and define the open admissible set
\begin{equation}\label{eq:def_set_S}
\mathcal S:=\bigl\{x:\ e_k\neq0,\ \forall k\in\mathcal E,\ g_k^\top g_k^*>\chi_k,\ \forall k\in\mathcal E^{\rm s}\bigr\}.
\end{equation}

The following lemmas present properties of \eqref{eq:funnel_potential}--\eqref{eq:psi_gradient} that are required for subsequent analysis. 

\begin{lem}[Properties of  the Barrier Potential]
\label{lem:funnel_potential}
Under Assumption~\ref{assum:separation}, the barrier potential \eqref{eq:funnel_potential} with $\chi_k$ generated by \eqref{eq:funnel_ode}, along with its gradient \eqref{eq:psi_gradient}, satisfies the following properties on the set $\mathcal S$:

(i) The state $\chi_k$ in \eqref{eq:funnel_ode} is continuously differentiable and nondecreasing, and satisfies $\chi_0\le\chi_k(t)\le\underline c_k$ for all $t\ge0$ and $\chi_k(t)=\underline c_k$ for all $t\ge T_{\rm R}$. Moreover, $0\le\dot\chi_k(t)\le\bar\varpi(1-\chi_k(t))$ for all $t\ge0$, where $\bar\varpi:=\frac{3}{2T_{\rm R}}\max_{k\in\mathcal E^{\rm s}}\ln\frac{1-\chi_0}{1-\underline c_k}$;

(ii) The edge gradient defined in \eqref{eq:psi_gradient} satisfies 
\begin{equation}\label{edge_gradient_bound}
 (e_k-e_k^{*})^{\top}\nabla_{e_k}\psi_k\ge \psi_k\ge0;
\end{equation}

(iii) Let $\mu\in(0,1)$. If $\varsigma_k<\mu$, then $\psi_k>(1-\mu)\kappa_k\underline e(1-\chi_k)\varsigma_k^{-q}$. Moreover, $\varsigma_k^{-1}\le\mu^{-1}+a_k(\chi_k)\psi_k^{1/q}$, where $a_k(\chi):=\bigl((1-\mu)\kappa_k\underline e(1-\chi)\bigr)^{-1/q}$.
\end{lem}

\textit{Proof:}
See Appendix \ref{Appendix:proof_funnel_potential}.
\hfill $\blacksquare$

Building upon the designed barrier potential $\psi_k$, we then formulate the acquisition potential as follows: 
\begin{equation}\label{eq:PA}
\begin{aligned}
&U(e,\chi)= e^\top(g-g^{*})+\sum\nolimits_{k\in\mathcal E^{\rm s}}\psi_k(e_k,\chi_k).
\end{aligned}
\end{equation}
Let $r_k^\top$ denote the $k$-th row of $H_f$, with $H_f$ defined in Section~\ref{subsec:graph}. 
Then \eqref{eq:def_e} implies $\partial e_k / \partial p_f = r_k^\top \otimes I_2=\bar r_k^\top$. 
Recall that $e_k^\top (g_k - g_k^*) = \Vert{}e_k\Vert{} - (g_k^*)^\top e_k$. Since $\nabla_{e_k} \Vert{}e_k\Vert{} = g_k$ by \eqref{eq:bearing_derivative}, it follows that $\nabla_{e_k} \!\left[ e_k^\top (g_k - g_k^*) \right] = g_k - g_k^*$.
By virtue of the above results and \eqref{eq:psi_gradient}, applying the chain rule yields the gradient of the potential function $U$ as
\begin{equation}\label{eq:RA}
\begin{aligned}
\nabla_{p_f} U
=& \sum_{k=1}^{m} \bar r_k (g_k - g_k^*) +\sum_{k \in \mathcal{E}^{\mathrm{s}}} \bar r_k \nabla_{e_k}\psi_k \\
=& \bar{H}_f^\top (g - g^*) + \bar{H}_f^\top \nabla_e\Psi,
\end{aligned}
\end{equation}
where $\Psi(e,\chi)=\sum_{k\in\mathcal E^{\rm s}}\psi_k(e_k,\chi_k)$, and the $k$-th block of $\nabla_e\Psi$ is $\nabla_{e_k}\psi_k$ if $k\in\mathcal E^{\rm s}$ and zero otherwise. 
\begin{lem}
\label{lem:coercivity}
Suppose that Assumptions~\ref{assum:acc-bound}--\ref{assum:positive-definite} hold. Let $\mathcal E_f=\{k\in\mathcal E: r_k\neq0\}$ denote the set of edges incident to at least one follower, $m_f=|\mathcal E_f|$, $\rho_H=\max_k\|r_k\|_2\le\sqrt2$. For the target configuration, denote $\bar e^*=\max_{k\in\mathcal E_f}\|e_k^*\|$, and $\lambda^*=\lambda_{\min}(\mathcal B_{ff}(p^*))>0$. Then, the following statements hold on the set $\mathcal S$:

(i) it holds that
\begin{equation}\label{eq:coercivity_chain}
U\ge\frac{\lambda^*\|\tilde p_f\|^2}{2(\bar e^*+\rho_H\|\tilde p_f\|)}\ge0,
\end{equation}
and, consequently, for any constant $E>0$, the condition $U\le E$ implies
\begin{equation}\label{eq:energy-to-position}
\|\tilde p_f\|\le\overline p(E):=\frac{\rho_HE+\sqrt{\rho_H^{2}E^{2}+2\lambda^*\bar e^{*}E}}{\lambda^*};
\end{equation}

(ii) it holds that
\begin{equation}\label{eq:current_radial_bound}
\tilde p_f^\top\nabla_{p_f}U\ge U+\frac{\tilde p_f^\top\mathcal B_{ff}(p)\tilde p_f}{2\bar e^*}\ge0.
\end{equation}
\end{lem}

\textit{Proof: }
See Appendix \ref{Appendix:proof_coercivity}.
\hfill $\blacksquare$

\begin{thm}[Rigidity Margin Acquisition Control]\label{thm:acquisition}
Consider an MAS consisting of a group of leaders and a group of followers described in \eqref{eq:dym} whose sensing graph contains a certificate subgraph $\mathcal G^{\rm s}$ constructed by Definitions~\ref{def:graph_construction} and~\ref{def:certificate_subgraph}, and let Assumptions~\ref{assum:acc-bound}--\ref{assum:positive-definite} hold. Suppose that the followers are driven by the control law \eqref{eq:phaseA_control}, with $\nabla_{e_k}\psi_k$ given by \eqref{eq:psi_gradient} and $\chi_k$ given by \eqref{eq:funnel_ode}. Then, for every initial condition, the following statements hold.

(i) The closed-loop solution exists on $[0,\infty)$ and remains in $\mathcal S$, and the closed-loop signals are bounded.

(ii) Bearing rigidity with margin $\underline\lambda$ is acquired no later than the prescribed time $T_{\rm R}$ and maintained thereafter:
\begin{equation}\label{eq:phaseA-safety}
\lambda_{\min}\bigl(\mathcal B_{ff}(t)\bigr)\ge \underline\lambda,{\,}  \forall t\ge T_{\rm R},
\end{equation}
where $\underline\lambda>0$ is given by \eqref{eq:rigidity_certificate} for a certificate subgraph $\mathcal G^{\rm s}$.
\end{thm}

\textit{Proof: }
Let $\bar v_r=\mathbf 1_{n_f}\otimes v_r$ and define $\zeta={\rm col}(\zeta_i)$ with $\zeta_i=v_i-k_1\xi_i$. For each undirected edge $k=(i,j)\in\mathcal E^{\rm s}$, noting that $\chi_{ij}$ and $\chi_{ji}$ coincide by the uniqueness of solutions to  \eqref{eq:funnel_ode}, it follows from $g_{ji}=-g_{ij}$ and \eqref{eq:psi_gradient} that $\nabla_{e_{ji}}\psi_{ji}=-\nabla_{e_{ij}}\psi_{ij}$. Using this antisymmetry and adapting the method in \cite{ZhaoShiyu_TAC_2019}, stacking $\xi_i$ in \eqref{eq:r_a_i} yields
\begin{equation}\label{eq:xi_stack}
\xi={\rm col}(\xi_i)=-\bar H_f^\top(g-g^*)-\bar H_f^\top\nabla_e\Psi=-\nabla_{p_f}U.
\end{equation}

Along any solution of \eqref{eq:dym} under \eqref{eq:phaseA_control} on an interval $[0,T)$ on which $x(t)\in\mathcal S$, one has $v_f=k_1\xi+\zeta=-k_1\nabla_{p_f}U+\zeta$. Moreover, differentiating $\zeta=v_f-k_1\xi$ and using \eqref{eq:phaseA_u} yields $\dot\zeta=u_f-k_1 \dot \xi=-k_2\zeta$. Then, one obtains
\begin{subequations}\label{eq:closed_loop_pf}
\begin{align}
&\dot{\tilde{p}}_f = \tilde{v}_f = -k_1 \nabla_{p_f} U + \zeta - \bar{v}_r, \label{eq:closed_loop_pf_a} \\
&\zeta(t) = e^{-k_2 t} \zeta(0). \label{eq:closed_loop_pf_b}
\end{align}
\end{subequations}

Consider the Lyapunov function candidate $U$ in \eqref{eq:PA}, which is continuously differentiable on $\mathcal S$ and, by \eqref{eq:coercivity_chain}, positive definite in $\tilde p_f$. 
Moreover,  \eqref{eq:funnel_potential} shows that $\psi_k$, and consequently $U$, tends to infinity as $g_k^\top g_k^*\downarrow\chi_k$. This establishes $U$ as a barrier Lyapunov function candidate associated with the funnel constraints. 

\textbf{(i) Local existence}. With $x$ defined above, the closed-loop system is governed by $\dot{\tilde p}_f=\tilde v_f$, $\dot{\tilde v}_f=u_f-\dot{\bar v}_r$, and \eqref{eq:funnel_ode}, which we write compactly as $\dot x=F(t,x)$. 
On $\mathcal S$, one has $\|e_k\|>0$ for $k\in\mathcal E$ and $g_k^\top g_k^*-\chi_k>0$ for $k\in\mathcal E^{\rm s}$, such that $\xi_i$ and $\dot\xi_i$ are smooth functions of $x$ and $\dot\chi$; hence, $F(t,x)$ is locally Lipschitz in $x$ on $\mathcal S$. 
Moreover, $F(t,x)$ depends on $t$ only through $v_r(t)$, $\dot v_r(t)$, and $\varpi_k(t)$, which are continuous by Assumption~\ref{assum:acc-bound} and \eqref{eq:funnel_ode}. 
Since $\|e_k(0)\|\ge\underline e$ by Assumption~\ref{assum:separation} and $g_k^\top(0)g_k^*\ge-1>\chi_0=\chi_k(0)$, the initial state satisfies $x(0)\in\mathcal S$ for every initial condition. 
Hence, by \cite[Theorem~3.1]{Khalil_nonlinear_2002}, there exists a maximal existence time $T_{\max}>0$ such that the closed-loop system has a unique solution $x(t)\in\mathcal S$ for all $t\in[0,T_{\max})$. 
In particular, \eqref{eq:closed_loop_pf} holds on $[0,T_{\max})$. 

\textbf{(ii) Position bound.} Let $\zeta_0=\|\zeta(0)\|=\|v_f(0)-k_1\xi(0)\|$. By \eqref{eq:closed_loop_pf_b} and $\|\bar v_r\|\le\sqrt{n_f}\,v_{\max}=:\beta$, one has $\|\zeta(t)-\bar v_r(t)\|\le \zeta_0e^{-k_2t}+\beta$ for all $t\in[0,T_{\max})$. Consider an auxiliary function $V_p=\frac12\|\tilde p_f\|^2$. Differentiating $V_p$ and using \eqref{eq:closed_loop_pf_a} and \eqref{eq:current_radial_bound} yield
\begin{equation}\label{eq:dot_vp}
\begin{aligned}
\dot V_p=\tilde p_f^\top\dot{\tilde p}_f=&-k_1\tilde p_f^\top\nabla_{p_f}U+\tilde p_f^\top(\zeta-\bar v_r)\\ \le& \|\tilde p_f\|(\zeta_0e^{-k_2t}+\beta).
\end{aligned}
\end{equation}

We then proceed with the proof by considering the following two cases: 

\textit{Case 1: $t\le T_{\rm R}$.} For any $\epsilon>0$, invoking \eqref{eq:dot_vp} and the inequality $\|\tilde p_f\|\le\sqrt{\|\tilde p_f\|^2+\epsilon^2}$ yields $\frac{\mathrm d}{\mathrm dt}\sqrt{2V_p+\epsilon^2}=\dot V_p/\sqrt{\|\tilde p_f\|^2+\epsilon^2}\le \zeta_0e^{-k_2t}+\beta$; integrating over $[0,t]$, utilizing the bound $\int_0^t(\zeta_0e^{-k_2s}+\beta)\,\mathrm ds\le\zeta_0/k_2+\beta T_{\rm R}$, and taking the limit as $\epsilon\to0$, we obtain $\|\tilde p_f(t)\|\le\|\tilde p_f(0)\|+\zeta_0/k_2+\beta T_{\rm R}$ for all $t\in[0,T_{\max})$ with $t\le T_{\rm R}$. 

\textit{Case 2: $t\ge T_{\rm R}$.} Lemma~\ref{lem:funnel_potential}(i) implies that $\chi_k(t)=\underline c_k$, and $x(t)\in\mathcal S$ gives $g_k^\top g_k^*>\underline c_k$ for all $k\in\mathcal E^{\rm s}$; hence, Lemma~\ref{lem:cone_to_certificate} yields $\mathcal B_{ff}(p(t))\succeq\underline\lambda I$. 
Moreover, noting that $e-e^*=\bar H_f\tilde p_f$, $\mathcal B_{ff}(p)=\bar H_f^\top{\rm diag}(P_{g_k})\bar H_f$, and that $P_{g_k}$ is symmetric and idempotent, it follows that $\tilde p_f^\top\mathcal B_{ff}(p)\tilde p_f=\sum_{k=1}^{m}\|P_{g_k}(e_k-e_k^*)\|^2$. Here, $e_k-e_k^*=0$ for $k\notin\mathcal E_f$ owing to $r_k=0$, whereas $\|P_{g_k}(e_k-e_k^*)\|=\|P_{g_k}e_k^*\|\le\|e_k^*\|\le\bar e^*$ for $k\in\mathcal E_f$ since $P_{g_k}e_k=0$. Consequently, $\underline\lambda\|\tilde p_f(t)\|^2\le\tilde p_f^\top\mathcal B_{ff}(p(t))\tilde p_f\le m_f(\bar e^*)^2$, which leads to $\|\tilde p_f(t)\|\le\bar e^*\sqrt{m_f/\underline\lambda}$ for all $t\in[T_{\rm R},T_{\max})$.

Combining Cases 1 and 2 yields, for all $t\in[0,T_{\max})$,
\begin{equation}\label{eq:position_bound}
\|\tilde p_f(t)\|\le \bar P:=\max\Bigl\{\|\tilde p_f(0)\|+\tfrac{\zeta_0}{k_2}+\beta T_{\rm R},\:\bar e^*\sqrt{\tfrac{m_f}{\underline\lambda}}\Bigr\}.
\end{equation}

\textbf{(iii) Energy bound.} By Lemma~\ref{lem:funnel_potential}(i), $\chi_k$ is continuously differentiable. 
Since $U$ is continuously differentiable on $\mathcal S$ and $\dot e=\bar H_f\dot{\tilde p}_f$, invoking \eqref{eq:RA} and \eqref{eq:closed_loop_pf} yields
\begin{equation}\label{eq:U_dot}
\begin{aligned}
\dot U&=(\nabla_{p_f}U)^\top\dot{\tilde p}_f+\sum\nolimits_{k\in\mathcal E^{\rm s}}\frac{\partial\psi_k}{\partial\chi_k}\dot\chi_k\\
&=-k_1\|\nabla_{p_f}U\|^2+(\nabla_{p_f}U)^\top(\zeta-\bar v_r)+\sum\nolimits_{k\in\mathcal E^{\rm s}}\frac{\partial\psi_k}{\partial\chi_k}\dot\chi_k.
\end{aligned}
\end{equation}

For the second term, $\|\zeta-\bar v_r\|\le \zeta_0+\beta$ and Young's inequality imply $(\nabla_{p_f}U)^\top(\zeta-\bar v_r)\le\frac{k_1}{2}\|\nabla_{p_f}U\|^2+\frac{(\zeta_0+\beta)^2}{2k_1}$. 
Fix $\mu\in(0,1)$. For the third term, differentiating \eqref{eq:funnel_potential} with respect to $\chi_k$, and then using $(1-g_k^\top g_k^*)/(g_k^\top g_k^*-\chi_k)=(1-\varsigma_k)/\varsigma_k<\varsigma_k^{-1}$, Lemma~\ref{lem:funnel_potential}(iii), and $0\le\dot\chi_k/(1-\chi_k)\le\bar\varpi$ from Lemma~\ref{lem:funnel_potential}(i), one obtains
\begin{equation}
\begin{aligned}
\frac{\partial\psi_k}{\partial\chi_k}\dot\chi_k
&=q\psi_k\Bigl(\frac{1}{g_k^\top g_k^*-\chi_k}-\frac{1}{1-\chi_k}\Bigr)\dot\chi_k\\
&=q\psi_k\frac{1-\varsigma_k}{\varsigma_k}\cdot\frac{\dot\chi_k}{1-\chi_k}\le q\bar\varpi\psi_k\varsigma_k^{-1}\\
&\le q\bar\varpi\bigl(\mu^{-1}\psi_k+\bar a\psi_k^{1+1/q}\bigr),
\end{aligned}
\end{equation}
where $\bar a=\max_{k\in\mathcal E^{\rm s}}a_k(\underline c_k)$, and the last inequality follows from $a_k(\chi_k)\le a_k(\underline c_k)\le\bar a$, since $a_k(\cdot)$ is increasing and $\chi_k\le\underline c_k$ by Lemma~\ref{lem:funnel_potential}(i). Since $\psi_k\ge0$ and $\sum_{k\in\mathcal E^{\rm s}}\psi_k\le U$, one has $\sum_{k\in\mathcal E^{\rm s}}\psi_k^{1+1/q}\le U^{1+1/q}$. Moreover, combining \eqref{eq:current_radial_bound} with $\mathcal{B}_{ff}(p)\succeq0$, the Cauchy--Schwarz inequality, and \eqref{eq:position_bound} yields $U\le\tilde p_f^\top\nabla_{p_f}U\le\bar P\|\nabla_{p_f}U\|$. Substituting these bounds into \eqref{eq:U_dot} yields, for all $t\in[0,T_{\max})$,
\begin{equation}\label{eq:Psi_dot_bound}
\begin{aligned}
\dot U&\le-\frac{k_1}{2}\|\nabla_{p_f}U\|^2+q\bar\varpi\bigl(\frac{U}{\mu}+\bar aU^{1+1/q}\bigr)+\frac{(\zeta_0+\beta)^2}{2k_1}\\
&\le-\frac{k_1}{2\bar P^2}U^2+q\bar\varpi\bigl(\frac{U}{\mu}+\bar aU^{1+1/q}\bigr)+\frac{(\zeta_0+\beta)^2}{2k_1}.
\end{aligned}
\end{equation}
Since $q>1$ (i.e., $1+1/q<2$), the negative term in \eqref{eq:Psi_dot_bound} dominates the positive terms for large $U$. Specifically, let
\begin{equation}\label{eq:Psi_max}
\begin{aligned}
U^\star=\max\Bigl\{\frac{\sqrt3(\zeta_0+\beta)\bar P}{k_1},\ \frac{6q\bar\varpi\bar P^2}{\mu k_1},\Bigl(\frac{6q\bar\varpi\bar a\bar P^2}{k_1}\Bigr)^{\frac{q}{q-1}}\Bigr\}.
\end{aligned}
\end{equation}
If $U \ge U^\star$, one has the following implications: (i) squaring $U \ge \tfrac{\sqrt{3}(\zeta_0+\beta)\bar P}{k_1}$ yields $\frac{(\zeta_0+\beta)^2}{2k_1} \le \frac{k_1}{6\bar P^2} U^2$; (ii) multiplying $U \ge \frac{6q\bar\varpi\bar P^2}{\mu k_1}$ by $\frac{k_1}{6\bar P^2} U$ yields $\tfrac{q\bar\varpi U}{\mu} \le \frac{k_1}{6\bar P^2} U^2$; and (iii) since $q > 1$, raising $U \ge (6q\bar\varpi\bar a\bar P^2/k_1)^{q/(q-1)}$ to the power $1 - 1/q$ and multiplying by $\frac{k_1}{6\bar P^2} U^{1+1/q}$ yields $q\bar\varpi\bar a U^{1+1/q} \le \frac{k_1}{6\bar P^2} U^2$. 
Combining these three inequalities with \eqref{eq:Psi_dot_bound}, one has $\dot U \le 0$ if $U \ge U^\star$. 
Hence, $U(t)\le U_{\max}:=\max\{U(0),U^\star\}$ for all $t\in[0,T_{\max})$. To see this, suppose otherwise for contradiction. Then, there exists $t_1\in(0,T_{\max})$ such that $U(t_1)>U_{\max}$. Letting $t_0=\sup\{t\in[0,t_1]:U(t)\le U_{\max}\}$, continuity implies $U(t_0)=U_{\max}$ and $U>U_{\max}\ge U^\star$ on $(t_0,t_1]$. Consequently, $\dot{U}\le 0$ on $(t_0,t_1]$, and the mean value theorem yields $U(t_1)\le U(t_0)=U_{\max}$, which contradicts $U(t_1)>U_{\max}$.
Moreover, since $\chi_k(0)=\chi_0<-1$ and $g_k^\top(0)g_k^*\ge-1$, one has $\varsigma_k(0)=(g_k^\top(0)g_k^*-\chi_0)/(1-\chi_0)\ge\varsigma_0:=(-1-\chi_0)/(1-\chi_0)>0$; together with \eqref{eq:PA}, \eqref{eq:funnel_potential}, and $1-g_k^\top g_k^*\le2$, this yields $U(0)\le2\sum_{k=1}^{m}\|e_k(0)\|+2\varsigma_0^{-q}\sum_{k\in\mathcal E^{\rm s}}\kappa_k\|e_k(0)\|$.

\textbf{(iv) Funnel margin.} Suppose that $\varsigma_k(t)<\mu$. Then, combining Lemma~\ref{lem:funnel_potential}(iii), $\psi_k\le U\le U_{\max}$, and $1-\chi_k\ge1-\underline c_k$ from Lemma~\ref{lem:funnel_potential}(i) yields $U_{\max}\ge\psi_k>(1-\mu)\kappa_k\underline e(1-\underline c_k)\varsigma_k^{-q}$, which leads to $\varsigma_k(t)>\bigl((1-\mu)\kappa_k\underline e(1-\underline c_k)/U_{\max}\bigr)^{1/q}$.
Thus, one has, for all $t\in[0,T_{\max})$, 
\begin{equation}\label{eq:funnel_margin}
\varsigma_k(t)\ge\underline\varsigma:=\min_{k\in\mathcal E^{\rm s}}\min\Bigl\{\mu,\Bigl(\frac{(1\!-\!\mu)\kappa_k\underline e(1-\underline c_k)}{U_{\max}}\Bigr)^{1/q}\Bigr\}>0.
\end{equation}

\textbf{(v) Global existence and boundedness.} From \eqref{eq:psi_gradient}, $(1-\chi_k)/(g_k^\top g_k^*-\chi_k)=\varsigma_k^{-1}$, $1-g_k^\top g_k^*\le2$, $\|P_{g_k}g_k^*\|\le1$, $(1-g_k^\top g_k^*)/(g_k^\top g_k^*-\chi_k)=(1-\varsigma_k)/\varsigma_k\le\varsigma_k^{-1}$, and \eqref{eq:funnel_margin}, one has $\|\nabla_{e_k}\psi_k\|\le\kappa_k\varsigma_k^{-q}(3+q\varsigma_k^{-1})\le\kappa_k\underline\varsigma^{-q}(3+q\underline\varsigma^{-1})$. Together with $\|g-g^*\|\le2\sqrt m$ and \eqref{eq:RA}, this implies that $\nabla_{p_f}U$ is bounded on $[0,T_{\max})$. 
Consequently, by \eqref{eq:closed_loop_pf}, the signal $\tilde v_f=-k_1\nabla_{p_f}U+\zeta-\bar v_r$ is bounded by a positive constant $\bar{v}_f$. 
Therefore, by Assumption~\ref{assum:separation}, Lemma~\ref{lem:funnel_potential}(i), and \eqref{eq:funnel_margin}, one has, for all $t\in[0,T_{\max})$, 
\begin{equation*}
x(t)\in\mathcal K:=\left\{x:\;
\begin{aligned}
&\|\tilde p_f\|\le\bar P,\ \|\tilde v_f\|\le\bar v_f,\\
&\|e_k\|\ge\underline e,\ k\in\mathcal E,\\
&\chi_0\le\chi_k\le\underline c_k,\ k\in\mathcal E^{\rm s},\\
&g_k^\top g_k^*-\chi_k\ge\underline\varsigma(1-\chi_k),\ k\in\mathcal E^{\rm s}
\end{aligned}
\right\}.
\end{equation*}

Since all defining constraints of $\mathcal{K}$ are non-strict inequalities and all state variables are bounded, $\mathcal{K}$ is closed and bounded, and hence compact. 
Furthermore, $\underline\varsigma(1-\chi_k)\ge\underline\varsigma(1-\underline c_k)>0$ ensures that $\mathcal{K}$ is a compact subset of $\mathcal{S}$ for all $t \in [0, T_{\max})$. 
Then, together with the continuity of $F(t,x)$ in $t$ and its local Lipschitz continuity in $x$ on $\mathcal{S}$ as established earlier, according to \cite[Theorem~3.3]{Khalil_nonlinear_2002}, we conclude that $T_{\max}=\infty$ and all the above bounds hold on $[0,\infty)$.
Moreover, $u_f$ is continuous in $(x,v_r,\dot\chi)$ on $\mathcal S\times\mathbb R^2\times\mathbb R^{|\mathcal E^{\rm s}|}$, and $(x(t),v_r(t),\dot\chi(t))$ remains in the compact set $\mathcal K\times\{v:\|v\|\le v_{\max}\}\times[0,\bar\varpi(1-\chi_0)]^{|\mathcal E^{\rm s}|}$ by Assumption~\ref{assum:acc-bound} and Lemma~\ref{lem:funnel_potential}(i); hence, $u_f$ is bounded on $[0,\infty)$, which proves the claim in (i). 

\textbf{(vi) Rigidity acquisition.} For $t\ge T_{\rm R}$, $\chi_k(t)=\underline c_k$ by Lemma~\ref{lem:funnel_potential}(i), and \eqref{eq:funnel_margin} yields $g_k^\top g_k^*=\chi_k+\varsigma_k(1-\chi_k)\ge\underline c_k+\underline\varsigma(1-\underline c_k)>\underline c_k$ for all $k\in\mathcal E^{\rm s}$. 
Consequently, Lemma~\ref{lem:cone_to_certificate} guarantees $h_i(t)>\underline h_i$ for all $i\in\mathcal V_f$. In conjunction with Theorem~\ref{thm:quantitative-rigidity-bound} and Corollary~\ref{cor:certificate-rigidity-bound}, this implies \eqref{eq:phaseA-safety}, thereby proving the claim in (ii). This completes the proof. 
\hfill $\blacksquare$

\begin{figure}[!t]
\centering
\includegraphics[width=0.6\columnwidth]{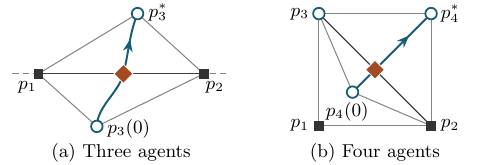}\par
\vspace{-3mm}
\caption{Unavoidable crossing of singular configurations during tracking}
\label{fig:singular_maneuver}
\end{figure}

\begin{rem}[Reason for Utilizing a Dynamic Barrier]
\label{rem:singular_maneuver}
In certain formation maneuvering tasks, traversing singular configurations may be unavoidable, motivating the design of a dynamic barrier governed by a contracting funnel state.
For instance, as illustrated in Fig.~\ref{fig:singular_maneuver}(a) and (b), the initial and target configurations of followers~$3$ and~$4$, respectively, are separated by singular configurations, thereby necessitating a traversal across them during the maneuver.
Under such a scenario, a static barrier enforcing a strictly positive margin away from singular configurations would render both maneuvers infeasible. 
In contrast, by utilizing a dynamic barrier potential with a funnel state contracting from the worst case, the proposed scheme permits such crossings during the transient phase.
\end{rem}

\subsection{Formation Tracking Control}\label{subsec:formation_tracking}

By Theorem~\ref{thm:acquisition}, the control law \eqref{eq:phaseA_control} ensures $\lambda_{\min}(\mathcal B_{ff})\ge\underline\lambda$ no later than $T_{\rm R}$ from any initial condition. 
Building on this acquired rigidity margin, this subsection develops a bearing-only formation tracking control scheme that (i) maintains  this margin for all subsequent time, and (ii) incorporates a rigidity-based velocity damping mechanism to achieve practical formation tracking under the time-varying leader velocity.

At an instant $T_{\rm s}\ge T_{\rm R}$ prescribed offline, the followers switch from \eqref{eq:phaseA_control} to the control law designed below. 
By Theorem~\ref{thm:acquisition}(i) and Lemma~\ref{lem:funnel_potential}(i),
$g_k^\top(T_{\rm s})g_k^*>\chi_k(T_{\rm s})=\underline c_k$ for all $k\in\mathcal E^{\rm s}$.
Define an admissible set for $t\ge T_{\rm s}$ as
\begin{equation}\label{eq:def_set_ST}
\begin{aligned}
\mathcal S':=\bigl\{(\tilde p_f,\tilde v_f):e_k\neq0,\ \forall k\in\mathcal E,\ g_k^\top g_k^*>\underline c_k,\ \forall k\in\mathcal E^{\rm s}\bigr\}.
\end{aligned}
\end{equation}

Therefore, for the first objective, maintaining the rigidity margin reduces to rendering $\mathcal S'$ forward invariant. 
To this end, the barrier potential \eqref{eq:funnel_potential} with $\chi_k=\underline c_k$, i.e., $\psi_k(e_k,\underline c_k)$, is employed for each $k\in\mathcal E^{\rm s}$.

For $t\ge T_{\rm s}$,  utilizing the gradient of the barrier potential \eqref{eq:funnel_potential} with $\chi_k=\underline c_k$ and $\varsigma_k=\tfrac{g_k^\top g_k^*-\underline c_k}{1-\underline c_k}$, we propose the formation tracking control law for follower $i$ as 
\begin{subequations}\label{eq:phaseB_control}
\begin{align}
&u_i={}k_p\sum\nolimits_{j\in\mathcal N_i}(g_{ij}-g_{ij}^{*})+k_p\sum\nolimits_{j\in\mathcal N_i^{\rm s}}\!\nabla_{e_{ij}}\psi_{ij}\notag\\
&\quad     
+k_v\sum\nolimits_{j\in\mathcal N_i}\operatorname{sat}_\nu(\dot g_{ij})+\eta\sum\nolimits_{j\in\mathcal N_i}P_{g_{ij}}\operatorname{sgn}(\dot g_{ij}),
\label{eq:phaseB_u}\\
&\nabla_{e_{ij}}\psi_{ij}=\kappa_{ij}\Bigl(\frac{1-\underline c_{ij}}{g_{ij}^\top g_{ij}^*-\underline c_{ij}}\Bigr)^{q}\Bigl[(1-g_{ij}^\top g_{ij}^*)g_{ij}\notag\\
&\qquad \qquad \qquad \quad-\Bigl(1+\frac{q(1-g_{ij}^\top g_{ij}^*)}{g_{ij}^\top g_{ij}^*-\underline c_{ij}}\Bigr)P_{g_{ij}}g_{ij}^*\Bigr],
 \label{eq:r_t_i}
\end{align}
\end{subequations}
where $k_p>0$ and $k_v>0$ are control gains and the design parameter $\eta$ is chosen according to \eqref{eq:gamma_T_condition}. For $z\in\mathbb R^2$ and a scalar $\nu>0$, $\operatorname{sat}_\nu(z)=\frac{z}{\max\{1,\|z\|/\nu\}}$ is a saturation function, 
which is a nonnegative scalar multiple of $z$ and satisfies $\|\operatorname{sat}_\nu(z)\|=\min\{\|z\|,\nu\}$.
Since $\operatorname{sgn}(\cdot)$ is discontinuous, the closed-loop solutions for $t\ge T_{\rm s}$ are understood in the sense of Filippov, and the Filippov set-valued map $K[\cdot]$ \cite{Shevitz_TAC_1994} satisfies $K[\operatorname{sgn}](z)=\{z/\|z\|\}$ for $z\neq0$ and $K[\operatorname{sgn}](0)=\{w\in\mathbb R^2:\|w\|\le1\}$; hence, $z^\top w=\|z\|$ for all $z\in\mathbb R^2$ and $w\in K[\operatorname{sgn}](z)$. 
Note that law \eqref{eq:phaseB_control} uses only bearing measurements $\{g_{ij},\dot g_{ij}\}_{j\in\mathcal N_i}$.

\begin{thm}[Formation Tracking]\label{thm:tracking}
Consider an MAS consisting of a group of leaders and a group of followers described in  \eqref{eq:dym} whose sensing graph contains a certificate subgraph $\mathcal G^{\rm s}$ constructed by Definitions~\ref{def:graph_construction} and \ref{def:certificate_subgraph}, 
and let Assumptions~\ref{assum:acc-bound}--\ref{assum:positive-definite} hold. 
Suppose that the followers are driven by the control law \eqref{eq:phaseA_control} on $[0,T_{\rm s})$ and by the control law \eqref{eq:phaseB_control} on $[T_{\rm s},\infty)$. 
Let the  control parameter $\eta$ satisfy 
\begin{equation}\label{eq:gamma_T_condition}
\eta>\frac{\sqrt{n_f}\,\delta_a}{\sqrt{\underline\lambda}}.
\end{equation}
Then, the following statements hold. 

(i) Bearing rigidity with margin $\underline\lambda$ is maintained, i.e., $\lambda_{\min}(\mathcal B_{ff}(t))\ge \underline\lambda$ for all $t\ge T_{\rm R}$. 

(ii) The system achieves global practical tracking, i.e., the velocity tracking error converges to zero, 
and the position tracking error converges to a neighborhood of zero characterized in  \eqref{eq:terminal_bound}, whose bound can be made as small as desired by increasing the control gain. 
\end{thm}

\textit{Proof: }
By Theorem~\ref{thm:acquisition}(i), the closed-loop solution under control law \eqref{eq:phaseA_control} exists, remains in $\mathcal S$, and is bounded on $[0,T_{\rm s}]$. Since $\chi_k(T_{\rm s})=\underline c_k$ by Lemma~\ref{lem:funnel_potential}(i), this yields $g_k^\top(T_{\rm s})g_k^*>\underline c_k$ for all $k\in\mathcal E^{\rm s}$, such that $y={\rm col}(\tilde p_f,\tilde v_f)$ satisfies $y(T_{\rm s})\in\mathcal S'$.

For $t\ge T_{\rm s}$, recalling that $\nabla_{e_{ji}}\psi_{ji}=-\nabla_{e_{ij}}\psi_{ij}$, we can express the control law \eqref{eq:phaseB_control} in the stacked form 
\begin{equation}\label{eq:phaseB_compact}
\begin{aligned}
u_f={}&-k_p\bar H_f^\top(g-g^*)-k_p\bar H_f^\top\nabla_e\Psi\\
&-k_v\bar H_f^\top{\rm Sat}_\nu(\dot g)-\eta\bar H_f^\top{\rm diag}(P_{g_k}){\rm sgn}(\dot g),
\end{aligned}
\end{equation}
where the $k$-th block of $\nabla_e\Psi$ is given by $\nabla_{e_k}\psi_k$ in \eqref{eq:r_t_i} if $k \in \mathcal{E}^{\rm s}$, and zero otherwise; $\mathrm{Sat}_\nu(\dot g)$ and $\mathrm{sgn}(\dot g)$ are defined by stacking $\operatorname{sat}_\nu(\dot g_k)$ and $\operatorname{sgn}(\dot g_k)$, respectively.

The closed-loop dynamics $\dot{\tilde p}_f=\tilde v_f$, $\dot{\tilde v}_f=u_f- \dot{\bar v}_r$ have a right-hand side that is measurable and locally bounded on $[T_{\rm s},\infty)\times\mathcal S'$ and dependent on $t$ only through the continuous signal $\dot v_r$. 
By \cite[\S7, Thm.~8]{Filippov_1988}, the existence of Filippov solutions from any initial state in $\mathcal S'$ is guaranteed. 
Let $y$ be any such solution starting from $y(T_{\rm s})$, defined on its maximal interval of existence $[T_{\rm s},T_{\max})$ in $\mathcal S'$. By the calculus for $K[\cdot]$ \cite{Shevitz_TAC_1994}, for almost all $t\in[T_{\rm s},T_{\max})$, there exists $w={\rm col}(w_1,\ldots,w_m)$ with $w_k\in K[\operatorname{sgn}](\dot g_k)$ such that
\begin{equation}\label{eq:phaseB_filippov}
\begin{aligned}
\dot{\tilde v}_f={}&-k_p\bar H_f^\top(g-g^*)-k_p\bar H_f^\top\nabla_e\Psi\\
&-k_v\bar H_f^\top{\rm Sat}_\nu(\dot g)-\eta\bar H_f^\top{\rm diag}(P_{g_k})w-\dot {\bar{v}}_r.
\end{aligned}
\end{equation}
Consider the Lyapunov function candidate
\begin{equation}\label{eq:VT}
W= k_p\underbrace{\bigl(e^\top(g-g^{*})+\sum\nolimits_{k\in\mathcal E^{\rm s}}\psi_k\bigr)}_{U}
+\frac12\|\tilde v_f\|^2,
\end{equation}
which is continuously differentiable on $\mathcal S'$ and satisfies $W\ge k_pU\ge0$ by Lemma~\ref{lem:coercivity}(i).
Since $\chi_k = \underline c_k$ remains constant on $[T_{\rm s}, \infty)$, it follows from \eqref{eq:RA} that $\dot U = (g-g^*)^\top\bar H_f\tilde v_f + (\nabla_e\Psi)^\top\bar H_f\tilde v_f$.
Combining this with \eqref{eq:phaseB_filippov}, one obtains, for almost all $t\in[T_{\rm s},T_{\max})$,
\begin{equation}\label{eq:VT_dot_eq1}
\begin{aligned}
\dot W
={}&k_p(g-g^*)^\top\bar H_f\tilde v_f+k_p(\nabla_e\Psi)^\top\bar H_f\tilde v_f+\tilde v_f^\top\dot{\tilde v}_f\\
={}&-k_v\tilde v_f^\top\bar H_f^\top{\rm Sat}_\nu(\dot g)-\eta\tilde v_f^\top\bar H_f^\top{\rm diag}(P_{g_k})w-\tilde v_f^\top\dot {\bar v}_r\\
={}&-k_v\sum\nolimits_{k=1}^{m}\dot e_k^\top\operatorname{sat}_\nu(\dot g_k)
-\eta\sum\nolimits_{k=1}^{m}\dot e_k^\top P_{g_k}w_k-\tilde v_f^\top\dot {\bar v}_r,
\end{aligned}
\end{equation}
where the last equality follows from $\dot e=\bar H_f\tilde v_f$. 
It follows from \eqref{eq:bearing_derivative} that $P_{g_k}\dot e_k = \|e_k\|\dot g_k$. This, combined with $P_{g_k} = P_{g_k}^\top = P_{g_k}^2$, implies that $\dot e_k^\top\dot g_k = \|e_k\|\|\dot g_k\|^2$.
Hence, one has $\dot e_k^\top\operatorname{sat}_\nu(\dot g_k)=\Vert{}e_k\Vert{}\min\{\Vert{}\dot g_k\Vert{}^2,\nu\Vert{}\dot g_k\Vert{}\}\ge0$.
Furthermore, since $w_k \in K[\operatorname{sgn}](\dot{g}_k)$, the properties of $K[\operatorname{sgn}]$ imply that
\begin{equation}\label{eq:edge_dissipation}
\begin{aligned}
\dot e_k^\top P_{g_k}w_k=\|e_k\|\dot g_k^\top w_k=\|e_k\|\|\dot g_k\|=\|P_{g_k}\dot e_k\|.
\end{aligned}
\end{equation}
Moreover, since $\mathcal B_{ff}=\bar H_f^\top{\rm diag}(P_{g_k})\bar H_f$ and $\lambda_{\min}(\mathcal B_{ff})\ge \underline\lambda$ on $\mathcal S'$, it follows that
\begin{equation}\label{eq:transverse_dissipation}
\begin{aligned}
\sum\nolimits_{k=1}^{m}\|P_{g_k}\dot e_k\|
&\ge\Bigl(\sum\nolimits_{k=1}^{m}\|P_{g_k}\dot e_k\|^2\Bigr)^{1/2}\\
&=\|{\rm diag}(P_{g_k})\bar H_f\tilde v_f\|
=\bigl(\tilde v_f^\top\mathcal B_{ff}\tilde v_f\bigr)^{1/2}\\
&\ge\sqrt{\underline\lambda}\,\|\tilde v_f\|,
\end{aligned}
\end{equation}
where the first inequality follows from $\|\cdot\|_1\ge\|\cdot\|_2$ and $\dot e=\bar H_f\tilde v_f$, and the equality follows from the idempotence of ${\rm diag}(P_{g_k})$.
Substituting \eqref{eq:edge_dissipation}, \eqref{eq:transverse_dissipation}, and $-\tilde v_f^\top\dot{\bar v}_r\le\sqrt{n_f}\,\delta_a\|\tilde v_f\|$ into \eqref{eq:VT_dot_eq1}, we obtain, for almost all $t\in[T_{\rm s},T_{\max})$, 
\begin{equation}\label{eq:VT_dot}
\begin{aligned}
\dot W
\le&-k_v\sum\nolimits_{k=1}^{m}\|e_k\|\min\{\|\dot g_k\|^2,\nu\|\dot g_k\|\}\\
&-(\eta\sqrt{\underline\lambda}-\sqrt{n_f}\,\delta_a)\|\tilde v_f\|\le 0,
\end{aligned}
\end{equation}
where the last inequality follows from \eqref{eq:gamma_T_condition}. 

Before proceeding, we introduce the following result.
\begin{prop}
\label{prop:T_max_statement}
For the closed-loop system considered in Theorem~\ref{thm:tracking}, there exists a compact set $\mathcal K'\subset\mathcal S'$ such that every maximal Filippov solution starting from $y(T_{\rm s})$ satisfies $y(t)\in\mathcal K'\subset\mathcal S'$ for all $t\ge T_{\rm s}$, i.e., $T_{\max}=\infty$.
\end{prop}

\textit{Proof: }
See Appendix~\ref{Appendix:proof_T_max}.
\hfill $\blacksquare$

Since $y(t)\in\mathcal K'\subset\mathcal S'$ for all $t\ge T_{\rm s}$, the set $\mathcal S'$ is forward invariant and $\lambda_{\min}(\mathcal B_{ff})\ge \underline\lambda$ is maintained for all $t\ge T_{\rm s}$, which,  together with Theorem~\ref{thm:acquisition}(ii) on $[T_{\rm R},T_{\rm s})$, proves (i).

Next, we establish the practical tracking results. Integrating \eqref{eq:VT_dot} over $[T_{\rm s},t]$ yields $c_v\int_{T_{\rm s}}^{t}\|\tilde v_f(\tau)\|\,\mathrm{d}\tau\le W(T_{\rm s})$ for all $t\ge T_{\rm s}$, with $c_v=\eta\sqrt{\underline\lambda}-\sqrt{n_f}\,\delta_a>0$ by \eqref{eq:gamma_T_condition}, such that $\tilde v_f\in L_1$, as $\tilde v_f$ is bounded on $[0,T_{\rm s}]$. 
Since the right-hand side of \eqref{eq:phaseB_filippov} is bounded on $\mathcal K'$, $\|\tilde v_f\|$ is uniformly continuous on $[T_{\rm s},\infty)$, and Barbalat's lemma \cite[Lemma~8.2]{Khalil_nonlinear_2002} yields $\lim_{t\to\infty}\tilde v_f(t)=0$.

Since $\tilde v_f\in L_1$, $\tilde p_f(t)=\tilde p_f(T_{\rm s})+\int_{T_{\rm s}}^{t}\tilde v_f(\tau)\,\mathrm{d}\tau$ converges to a limit $\tilde p_f^\infty$ as $t\to\infty$; together with $\tilde v_f(t)\to0$, this yields $y(t)\to{\rm col}(\tilde p_f^\infty,0)\in\mathcal K'\subset\mathcal S'$, since $\mathcal K'$ is closed. Let the superscript $\infty$ denote the value of a quantity at $\tilde p_f=\tilde p_f^\infty$. By continuity on $\mathcal S'$, $\nabla_{p_f}U(t)\to(\nabla_{p_f}U)^\infty$, $g_k(t)\to g_k^\infty$, and $\mathcal B_{ff}(p(t))\to\mathcal B_{ff}^\infty$ as $t\to\infty$. Moreover, \eqref{eq:bearing_derivative} implies $\|\dot g_k\|\le\|\dot e_k\|/\|e_k\|\le\rho_H\|\tilde v_f\|/\underline e$, such that $\dot g(t)\to0$ and ${\rm Sat}_\nu(\dot g(t))\to0$ as $t\to\infty$. 
Since $v_f=\tilde v_f+\bar v_r$, \eqref{eq:phaseB_filippov} yields, for almost all $t\ge T_{\rm s}$,
\begin{equation}\label{eq:vf_dynamics}
\dot v_f=-k_p\nabla_{p_f}U-k_v\bar H_f^\top{\rm Sat}_\nu(\dot g)-z,
\end{equation}
where $z=\eta\bar H_f^\top{\rm diag}(P_{g_k})w$ is measurable by \eqref{eq:vf_dynamics} and bounded, and hence integrable on every compact interval. 
Integrating \eqref{eq:vf_dynamics} over $[T_{\rm s},T]$ and dividing by $T-T_{\rm s}$ yields, for all $T>T_{\rm s}$,
\begin{equation}\label{eq:average_balance}
\begin{aligned}
&\frac{v_f(T)-v_f(T_{\rm s})}{T-T_{\rm s}}
+\frac{k_p}{T-T_{\rm s}}\int_{T_{\rm s}}^{T}\nabla_{p_f}U\,\mathrm{d}\tau\\
&\quad+\frac{k_v}{T-T_{\rm s}}\int_{T_{\rm s}}^{T}\bar H_f^\top{\rm Sat}_\nu(\dot g)\,\mathrm{d}\tau
=-\frac{1}{T-T_{\rm s}}\int_{T_{\rm s}}^{T}z\,\mathrm{d}\tau.
\end{aligned}
\end{equation}

As $T\to\infty$, the first term on the left-hand side of \eqref{eq:average_balance} vanishes since $\|v_f\|\le\|\tilde v_f\|+\sqrt{n_f}\,v_{\max}$ is bounded, and the second and third terms converge to $k_p(\nabla_{p_f}U)^\infty$ and $0$, respectively. 
Therefore, premultiplying \eqref{eq:average_balance} by the constant vector $(\tilde p_f^\infty)^\top$ and letting $T\to\infty$ yields
\begin{equation*}
k_p(\tilde p_f^\infty)^\top(\nabla_{p_f}U)^\infty
=-\lim_{T\to\infty}\frac{1}{T-T_{\rm s}}\int_{T_{\rm s}}^{T}
(\tilde p_f^\infty)^\top z(\tau)\,\mathrm{d}\tau.
\end{equation*}

Note that the $k$-th block of $\bar H_f\tilde p_f^\infty$ is $e_k^\infty-e_k^*$, which vanishes for $k\notin\mathcal E_f$ since $r_k=0$.
Combining this with $\|w_k(t)\|\le1$, it follows that, for almost all $t\ge T_{\rm s}$,
\begin{equation*}
\bigl|(\tilde p_f^\infty)^\top z(t)\bigr|
\le\eta\sum\nolimits_{k\in\mathcal E_f}\bigl\|P_{g_k(t)}(e_k^\infty-e_k^*)\bigr\|,
\end{equation*}
whose right-hand side converges to $\eta\sum_{k\in\mathcal E_f}\|P_{g_k^\infty}(e_k^\infty-e_k^*)\|$ as $t\to\infty$.

Combining the analysis above with \eqref{eq:current_radial_bound} yields
\begin{equation*}
\begin{aligned}
&k_p(\tilde p_f^\infty)^\top\mathcal B_{ff}^\infty\tilde p_f^\infty\le 2\bar e^*k_p(\tilde p_f^\infty)^\top(\nabla_{p_f}U)^\infty\\
&\quad\le2\bar e^*\eta\sum\nolimits_{k\in\mathcal E_f}\bigl\|P_{g_k^\infty}(e_k^\infty-e_k^*)\bigr\|\\
&\quad\le2\bar e^*\eta\sqrt{m_f}\bigl((\tilde p_f^\infty)^\top\mathcal B_{ff}^\infty\tilde p_f^\infty\bigr)^{1/2},
\end{aligned}
\end{equation*}
where the last step follows from the Cauchy--Schwarz inequality and the symmetry and idempotence of $P_{g_k^\infty}$. 
Since the quadratic form is nonnegative, this inequality further yields $((\tilde p_f^\infty)^\top\mathcal B_{ff}^\infty\tilde p_f^\infty)^{1/2}\le2\bar e^*\sqrt{m_f}\,\eta/k_p$. Moreover, $\lambda_{\min}(\mathcal B_{ff}(p(t)))\ge\underline\lambda$ for all $t\ge T_{\rm s}$, such that $\sqrt{\underline\lambda}\|\tilde p_f^\infty\| \le ((\tilde p_f^\infty)^\top\mathcal B_{ff}^\infty\tilde p_f^\infty)^{1/2}$. Therefore, one has
\begin{equation}\label{eq:terminal_bound}
\lim_{t\to\infty}\|\tilde p_f(t)\|=\|\tilde p_f^\infty\|\le b(k_p):=\frac{2\bar e^*\sqrt{m_f}\,\eta}{k_p\sqrt{\underline\lambda}}.
\end{equation}

Observe that the bound $b(k_p)$ can be made as small as desired by increasing the control gain $k_p$. Combining this with $\lim_{t\to\infty}\tilde v_f(t)=0$ completes the proof.
\hfill $\blacksquare$

\section{Simulation}\label{Sec:simulation}

%%%%%%%%%%%%%%%%%%%%%%%%%%%%%%%%%%%%%%%%%%%%%%%%%%%%%%%%
\begin{figure*}[t]
\centering
\includegraphics[width=\textwidth]{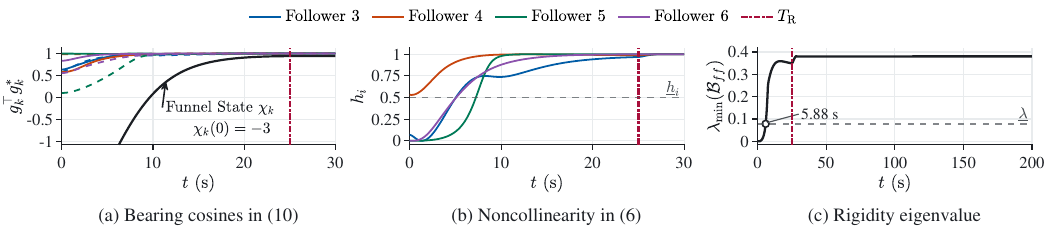}\par
\vspace{-2mm}
\caption{Rigidity margin acquisition. (a) Bearing cosines for neighbors $i_1$ (solid) and $i_2$ (dashed), with funnel state $\chi_k(t)$. (b) Noncollinearity measures $h_i$ and thresholds $\underline{h}_i$. (c) $\lambda_{\min}(\mathcal{B}_{ff})$ reaches $\underline{\lambda}$  before $T_{\rm R}=25$~s.}
\label{fig:rigidity}
\end{figure*}

\begin{figure*}[t]
\centering
\includegraphics[width=\textwidth]{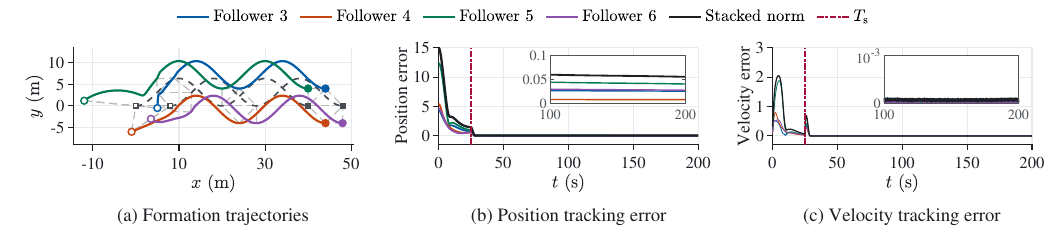}\par
\vspace{-2mm}
\caption{Formation tracking. (a) Agent trajectories with snapshots shown at $0$, $25$, $100$, and $200$~s (light gray dashed lines). (b) Position error norms. (c) Velocity error norms.}
\label{fig:tracking}
\end{figure*}
%%%%%%%%%%%%%%%%%%%%%%%%%%%%%%%%%%%%%%%%%%%%%%%%%%%%%%%%

Consider six agents with leaders $\mathcal V_\ell=\{1,2\}$ and followers $\mathcal V_f=\{3,4,5,6\}$. 
The graph is constructed from the leader seed $\{1,2\}$ by operation in Definition~\ref{def:graph_construction}, with $\mathcal N_3^-=\mathcal N_4^-=\{1,2\}$, $\mathcal N_5^-=\{3,1\}$, and $\mathcal N_6^-=\{4,2\}$. 
The target positions at $t=0$ are $p_1^*=(0,0)$, $p_2^*=(8,0)$, $p_3^*=(4,4)$, $p_4^*=(4,-4)$, $p_5^*=(0,4)$, and $p_6^*=(8,-4)$. 
The leaders start at their target positions and move with $v_r(t)=[0.2,\,0.2\sin(\pi t/50)]^\top$. 
The followers start at $p_3(0)=(5,-0.5)$, $p_4(0)=(-1,-6)$, $p_5(0)=(-12,1.2)$, and $p_6(0)=(3.5,-3)$ with $v_i(0)=(0,0)$.
The simulation is run for $200~\mathrm{s}$ with $T_{\mathrm{R}} = T_{\mathrm{s}} = 25~\mathrm{s}$.
For each follower $i\in\mathcal V_f$, we set $\underline h_i=0.5$ and $\underline c_k=\cos20.25^\circ$ for all $k\in\mathcal E^{\rm s}$.
The parameters and gains are chosen as $\kappa_k=0.01$, $q=2$, $\chi_0=-3$, $k_1=4.4$, $k_2=0.18$, $k_p = 12.5$, $k_v = 13$, $\eta = 0.1$, and $\nu = 1$.

Note that the initial configuration is set to be singular, i.e., $\lambda_{\min}(\mathcal B_{ff}(0))=0$. 
Moreover, the initial configuration is specially set so that the formation must pass through a singular configuration during the rigidity acquisition process.
The results are shown in Figs.~\ref{fig:rigidity} and \ref{fig:tracking}. 
We can see that, despite the initial singular configuration (see the green and purple curves in Fig. \ref{fig:rigidity}(b) and the initial rigidity eigenvalue in Fig. \ref{fig:rigidity}(c)) and the need to traverse singular configurations (indicated by the blue curve in Fig. \ref{fig:rigidity}(b) and the temporary vanishing of the rigidity eigenvalue in Fig. \ref{fig:rigidity}(c)), the certified rigidity margin is achieved prior to $T_{\mathrm{R}}$ and is maintained thereafter.
This validates the effectiveness of the proposed rigidity margin acquisition law.

After switching to the formation tracking law, the velocity error converges to zero, and the position error remains within a small neighborhood of zero, as shown in Fig. \ref{fig:tracking}. 
Together with the maintained rigidity margin, these results illustrate the practical formation tracking established in Theorem~\ref{thm:tracking}.

\section{Conclusion}\label{Sec:conclusion}

This paper has investigated the rigidity margin acquisition control problem for bearing-only formations and its application in formation tracking. 
First, a locally verifiable geometry certificate is derived to identify singular configurations and quantify the rigidity margin in their vicinity. 
Based on this certificate, a bearing-only, communication-free control law is designed by integrating a barrier potential with dynamic funnel states. 
For any initial condition, it acquires a certified rigidity margin within a prescribed time and maintains it thereafter. 
Building upon this guaranteed rigidity margin, a bearing-only formation tracking control law is further developed to achieve practical formation tracking. 
Future work will explore control mechanisms that enforce the collision avoidance while removing Assumption~\ref{assum:separation}.

\appendices

\section{Proof of Lemma \ref{lem:existing_of_2-out_degree}} \label{Appendix:proof_2-out_degree}
Orienting every edge of $\mathcal{G}$ from its $\sqsubset$-later endpoint to its $\sqsubset$-earlier endpoint is well-defined, since $\sqsubset$ is a strict total order on $\mathcal{V}$. Then the out-neighbors of every vertex are its $\sqsubset$-earlier neighbors. Moreover, a directed cycle through a vertex $x$ would imply $x\sqsubset x$ by transitivity, which is a contradiction, thereby establishing (ii). 
It remains to show that every follower has exactly two out-neighbors. Since neither operation in Definition~\ref{def:graph_construction} alters the order among existing vertices, each edge is oriented uniquely upon its addition. Specifically, during vertex addition, the condition $j, k \sqsubset i$ ensures that the newly added edges are directed from $i$ to $j$ and $k$. In edge splitting, the relations $b \sqsubset a$ and $c \sqsubset a$ imply $b, c \sqsubset i \sqsubset a$, meaning that the edge directed from $a$ to $b$ is replaced by edges from $a$ to $i$, from $i$ to $b$, and from $i$ to $c$. Thus, each operation endows the new follower $i$ with exactly two out-neighbors while leaving the number of out-neighbors of every existing vertex unchanged. An induction over these operations completes the proof. \hfill $\blacksquare$

\section{Proof of Lemma \ref{lem:funnel_potential}} \label{Appendix:proof_funnel_potential}
\textbf{Proof of (i).} Since $\chi_0<-1$ and $\underline c_k\in(0,1)$, one has $\ln\frac{1-\chi_0}{1-\underline c_k}>0$, such that $\varpi_k$ in \eqref{eq:funnel_ode} is nonnegative and continuous (its first branch vanishes at $t=T_{\rm R}$). Hence, \eqref{eq:funnel_ode} has the unique continuously differentiable solution $1-\chi_k(t)=(1-\chi_0)\exp\bigl(-\int_0^t\varpi_k(s)\,\mathrm ds\bigr)$, where the integral is nondecreasing in $t$, vanishes at $t=0$, and equals $\ln\frac{1-\chi_0}{1-\underline c_k}$ for all $t\ge T_{\rm R}$ since $\int_0^{T_{\rm R}}t(T_{\rm R}-t)\,\mathrm dt=T_{\rm R}^3/6$. Thus, $\chi_k$ is nondecreasing, $\chi_0\le\chi_k(t)\le\underline c_k$ for all $t\ge0$, and $\chi_k(t)=\underline c_k$ for all $t\ge T_{\rm R}$. 
Finally, $t(T_{\rm R}-t)\le T_{\rm R}^2/4$ yields $0\le\varpi_k(t)\le\frac{3}{2T_{\rm R}}\ln\frac{1-\chi_0}{1-\underline c_k}\le\bar\varpi$, and multiplying by $1-\chi_k(t)\ge1-\underline c_k>0$ yields $0\le\dot\chi_k(t)\le\bar\varpi(1-\chi_k(t))$ for all $t\ge0$.

\textbf{Proof of (ii).} By $g_k^\top P_{g_k}=0$, it follows from \eqref{eq:psi_gradient} that $e_k^\top\nabla_{e_k}\psi_k=\kappa_k\varsigma_k^{-q}\Vert{}e_k\Vert{}(1-g_k^\top g_k^*)=\psi_k$.
Moreover, using $(g_k^*)^\top P_{g_k}g_k^*=1-(g_k^\top g_k^*)^2=(1-g_k^\top g_k^*)(1+g_k^\top g_k^*)$ yields
\begin{equation*}
\begin{aligned}
&(g_k^*)^\top\nabla_{e_k}\psi_k\\
&=\kappa_k\varsigma_k^{-q}(1\!-\!g_k^\top g_k^*)\bigl[g_k^\top g_k^*-\bigl(1+\frac{q(1\!-\!g_k^\top g_k^*)}{g_k^\top g_k^*-\chi_k}\bigr)(1\!+\!g_k^\top g_k^*)\bigr]\\
&=-\kappa_k\varsigma_k^{-q}(1\!-\!g_k^\top g_k^*)\Bigl[1+\frac{q(1\!-\!g_k^\top g_k^*)(1\!+\!g_k^\top g_k^*)}{g_k^\top g_k^*-\chi_k}\Bigr]\le0,
\end{aligned}
\end{equation*}
where the inequality holds since $g_k^\top g_k^*-\chi_k>0$ on the set $\mathcal S$. Thus, $(e_k-e_k^{*})^\top\nabla_{e_k}\psi_k=\psi_k-\|e_k^*\|(g_k^*)^\top\nabla_{e_k}\psi_k\ge\psi_k$, and $\psi_k\ge0$ follows directly from \eqref{eq:funnel_potential} and \eqref{eq:def_set_S}.

\textbf{Proof of (iii).} In view of $1-g_k^\top g_k^*=(1-\chi_k)(1-\varsigma_k)$ and $\|e_k\|\ge\underline e$ from Assumption~\ref{assum:separation}, it follows that $\psi_k\ge\kappa_k\underline e(1-\chi_k)(1-\varsigma_k)\varsigma_k^{-q}$. If $\varsigma_k<\mu$, then $1-\varsigma_k>1-\mu$, and hence $\psi_k>(1-\mu)\kappa_k\underline e(1-\chi_k)\varsigma_k^{-q}$, which implies that $\varsigma_k^{-1}<a_k(\chi_k)\psi_k^{1/q}$. If $\varsigma_k\ge\mu$, one has $\varsigma_k^{-1}\le\mu^{-1}$. Then, in both cases, it holds that $\varsigma_k^{-1}\le\mu^{-1}+a_k(\chi_k)\psi_k^{1/q}$.  \hfill $\blacksquare$

\section{Proof of Lemma \ref{lem:coercivity}} 
\label{Appendix:proof_coercivity}

Let $\Delta e_k=e_k-e_k^*=(r_k^\top\otimes I_2)\tilde p_f$ for $k=1,\ldots,m$. For $k\notin\mathcal E_f$, one has $r_k=0$, which implies $\Delta e_k=0$ and $g_k=g_k^*$. 
Moreover, $\sum_{k=1}^{m}\|P_{g_k}\Delta e_k\|^2=\tilde p_f^\top\mathcal B_{ff}(p)\tilde p_f$ by the symmetry and idempotence of $P_{g_k}$ and $\mathcal B_{ff}(p)=\bar H_f^\top{\rm diag}(P_{g_k})\bar H_f$. Analogous to the proof of Corollary~\ref{cor:certificate-rigidity-bound}, combining \eqref{eq:B_quadratic_form} with $\mathcal{E}^{\rm s}\subseteq\mathcal E$ yields $\mathcal B_{ff}(p^*)\succeq\mathcal B^{\rm s(*)}_{ff}$, which implies $\lambda^*>0$ since $\mathcal B^{\rm s(*)}_{ff}\succ0$ by Assumption~\ref{assum:positive-definite}.

According to $P_{g_k^*}\Delta e_k=P_{g_k^*}e_k=\|e_k\|P_{g_k^*}g_k$, $P_{g_k}\Delta e_k=-P_{g_k}e_k^*=-\|e_k^*\|P_{g_k}g_k^*$, and $\|P_{g_k^*}g_k\|^2=\|P_{g_k}g_k^*\|^2=1-(g_k^\top g_k^*)^2$, one has, for $k=1,\ldots,m$,
\begin{equation}\label{eq:edge_common}
\begin{aligned}
\frac{\|P_{g_k^*}\Delta e_k\|^2}{\|e_k\|^2}=\frac{\|P_{g_k}\Delta e_k\|^2}{\|e_k^*\|^2}=1-(g_k^\top g_k^*)^2\le2(1-g_k^\top g_k^*),
\end{aligned}
\end{equation}
where the inequality follows from $g_k^\top g_k^* \in [-1,1]$.

\textbf{Proof of (i).} Since $\psi_k\ge0$ by \eqref{edge_gradient_bound}, it follows from \eqref{eq:PA} that $U\ge e^\top(g-g^*)=\sum_{k=1}^{m}\|e_k\|(1-g_k^\top g_k^*)$. For $k\in\mathcal E_f$, multiplying \eqref{eq:edge_common} by $\|e_k\|/2$ and then using $\|e_k\|\le\|e_k^*\|+\|r_k\|_2\|\tilde p_f\|\le\bar e^*+\rho_H\|\tilde p_f\|$ yield $\|e_k\|(1-g_k^\top g_k^*)\ge\|P_{g_k^*}\Delta e_k\|^2/(2\|e_k\|)\ge\|P_{g_k^*}\Delta e_k\|^2/(2(\bar e^*+\rho_H\|\tilde p_f\|))$. Summing over $k=1,\ldots,m$ thus yields $U\ge\tilde p_f^\top\mathcal B_{ff}(p^*)\tilde p_f/\bigl(2(\bar e^*+\rho_H\|\tilde p_f\|)\bigr)$, which, in view of $\mathcal B_{ff}(p^*)\succeq\lambda^*I$, establishes \eqref{eq:coercivity_chain}. 
Furthermore, for $U\le E$, \eqref{eq:coercivity_chain} implies $\lambda^*\|\tilde p_f\|^{2}\le2E(\bar e^{*}+\rho_H\|\tilde p_f\|)$, and solving this quadratic inequality for $\|\tilde p_f\|$ leads to \eqref{eq:energy-to-position}.

\textbf{Proof of (ii).} Combining  $e-e^{*}=\bar H_f\tilde p_f$ with \eqref{eq:RA} yields
\begin{equation}\label{eq:pf_RA}
\tilde p_f^{\top}\nabla_{p_f}U=(e-e^{*})^{\top}(g-g^{*})
+\sum_{k\in\mathcal E^{\rm s}}(e_k-e_k^{*})^{\top}\nabla_{e_k}\psi_k.
\end{equation}
Since $e_k=\|e_k\|g_k$ and $e_k^{*}=\|e_k^{*}\|g_k^{*}$, 
it then holds that $(e_k-e_k^{*})^{\top}(g_k-g_k^{*})=(\|e_k\|+\|e_k^{*}\|)(1-g_k^{\top}g_k^{*})$. For $k\in\mathcal E_f$, multiplying \eqref{eq:edge_common} by $\|e_k^*\|/2$ and then using $\|e_k^*\|\le\bar e^*$ yield $\|e_k^*\|(1-g_k^\top g_k^*)\ge\|P_{g_k}\Delta e_k\|^2/(2\|e_k^*\|)\ge\|P_{g_k}\Delta e_k\|^2/(2\bar e^*)$. Hence, summing $(e_k-e_k^{*})^{\top}(g_k-g_k^{*})$ over $k=1,\ldots,m$ yields $(e-e^*)^\top(g-g^*)=e^\top(g-g^*)+\sum_{k=1}^{m}\|e_k^*\|(1-g_k^\top g_k^*)\ge e^\top(g-g^*)+\tilde p_f^\top\mathcal B_{ff}(p)\tilde p_f/(2\bar e^*)$. 
Moreover, in view of \eqref{edge_gradient_bound}, the barrier terms in \eqref{eq:pf_RA} satisfy $\sum_{k\in\mathcal E^{\rm s}}(e_k-e_k^*)^\top\nabla_{e_k}\psi_k\ge\Psi$.
Adding these two inequalities and using \eqref{eq:PA} yields the first inequality in \eqref{eq:current_radial_bound}; the second follows from $U\ge0$ by \eqref{eq:coercivity_chain} and $\mathcal B_{ff}(p)\succeq0$. This completes the proof.  \hfill $\blacksquare$

\section{Proof of Proposition \ref{prop:T_max_statement}} 
\label{Appendix:proof_T_max}

By \eqref{eq:VT_dot}, $W(t)\le W(T_{\rm s})$ for all $t\in[T_{\rm s},T_{\max})$, where $W(T_{\rm s})<\infty$ since $y(T_{\rm s})\in\mathcal S'$. 
Then, $\psi_k\le U\le W(T_{\rm s})/k_p$ for $k\in\mathcal E^{\rm s}$. 
If $\varsigma_k(t)<\mu$, Lemma~\ref{lem:funnel_potential}(iii) with $\chi_k=\underline c_k$ and a fixed $\mu\in(0,1)$ yields $W(T_{\rm s})/k_p\ge\psi_k>(1-\mu)\kappa_k\underline e(1-\underline c_k)\varsigma_k^{-q}$; thus, one has, for all $t\in[T_{\rm s},T_{\max})$ and $k\in\mathcal E^{\rm s}$,
\begin{equation*}
\varsigma_k(t){\!}\ge\underline\varsigma'{\!}:={\!}\min_{k\in\mathcal E^{\rm s}}\min\Big\{\mu,\Big(\frac{(1{\!}-{\!}\mu)\kappa_k\underline e\,k_p(1{\!}-{\!}\underline c_k)}{W(T_{\rm s})}\Big)^{\frac{1}{q}}\Big\}>0.
\end{equation*}

Moreover, $\|\tilde v_f\|\le\sqrt{2W(T_{\rm s})}$, and $\|\tilde p_f\|\le\overline p(W(T_{\rm s})/k_p)$ by \eqref{eq:energy-to-position}.
Therefore, together with Assumption~\ref{assum:separation}, $y$ remains in the compact set $\mathcal K'\subset\mathcal S'$ defined by the aforementioned bounds, along with $\|e_k\|\ge\underline e$, $k\in\mathcal E$, and $g_k^\top g_k^*-\underline c_k\ge\underline\varsigma'(1-\underline c_k)$, $k\in\mathcal E^{\rm s}$, on which the right-hand side of \eqref{eq:phaseB_filippov} is bounded.
Since the closed-loop right-hand side is measurable and locally bounded on $[T_{\rm s},\infty)\times\mathcal S'$, 
according to \cite[\S7, Thm.~9]{Filippov_1988}, each Filippov solution lying within a closed bounded domain $D\subset[T_{\rm s},\infty)\times\mathcal S'$ can be continued up to the boundary of $D$. For an arbitrary $T>T_{\rm s}$, take $D=[T_{\rm s},T]\times\mathcal K''$, where $\mathcal K''\subset\mathcal S'$ is a compact neighborhood of $\mathcal K'$. 
Since $y(t)\in\mathcal K'$ for all $t\in[T_{\rm s},T_{\max})$, the graph of $y$ can reach the boundary of $D$ only at $t=T$, and the maximality of $y$ thus implies $T_{\max}\ge T$. Hence, $T_{\max}=\infty$.  \hfill $\blacksquare$

% {\appendix[Proof of the Zonklar Equations]
% Use $\backslash${\tt{appendix}} if you have a single appendix:
% Do not use $\backslash${\tt{section}} anymore after $\backslash${\tt{appendix}}, only $\backslash${\tt{section*}}.
% If you have multiple appendixes use $\backslash${\tt{appendices}} then use $\backslash${\tt{section}} to start each appendix.
% You must declare a $\backslash${\tt{section}} before using any $\backslash${\tt{subsection}} or using $\backslash${\tt{label}} ($\backslash${\tt{appendices}} by itself
%  starts a section numbered zero.)}

%{\appendices
%\section*{Proof of the First Zonklar Equation}
%Appendix one text goes here.
% You can choose not to have a title for an appendix if you want by leaving the argument blank
%\section*{Proof of the Second Zonklar Equation}
%Appendix two text goes here.}

\bibliographystyle{IEEEtran}
\bibliography{reference_for_Trans}

% Generated by IEEEtran.bst, version: 1.14 (2015/08/26)
\begin{thebibliography}{10}
\providecommand{\url}[1]{#1}
\csname url@samestyle\endcsname
\providecommand{\newblock}{\relax}
\providecommand{\bibinfo}[2]{#2}
\providecommand{\BIBentrySTDinterwordspacing}{\spaceskip=0pt\relax}
\providecommand{\BIBentryALTinterwordstretchfactor}{4}
\providecommand{\BIBentryALTinterwordspacing}{\spaceskip=\fontdimen2\font plus
\BIBentryALTinterwordstretchfactor\fontdimen3\font minus \fontdimen4\font\relax}
\providecommand{\BIBforeignlanguage}[2]{{%
\expandafter\ifx\csname l@#1\endcsname\relax
\typeout{** WARNING: IEEEtran.bst: No hyphenation pattern has been}%
\typeout{** loaded for the language `#1'. Using the pattern for}%
\typeout{** the default language instead.}%
\else
\language=\csname l@#1\endcsname
\fi
#2}}
\providecommand{\BIBdecl}{\relax}
\BIBdecl

\bibitem{OH_Auto_2015}
K.-K. Oh, M.-C. Park, and H.-S. Ahn, ``A survey of multi-agent formation control,'' \emph{Automatica}, vol.~53, pp. 424--440, Mar. 2015, {doi}: 10.1016/\allowbreak{}j.\allowbreak{}automatica.\allowbreak{}2014.\allowbreak{}10.\allowbreak{}022.

\bibitem{Nguyen_TCYB_2024}
T.~T. Nguyen, D.~V. Vu, T.~V. Pham, and M.~H. Trinh, ``Bearing-constrained leader-follower formation of single-integrators with disturbance rejection: Adaptive variable-structure approaches,'' \emph{IEEE Trans. Cybern.}, vol.~54, no.~11, pp. 6283--6296, Nov. 2024, {doi}: 10.1109/\allowbreak{}TCYB.\allowbreak{}2024.\allowbreak{}3446746.

\bibitem{Li_TCYB_2022}
Z.~Li, H.~Tnunay, S.~Zhao, W.~Meng, S.~Q. Xie, and Z.~Ding, ``Bearing-only formation control with prespecified convergence time,'' \emph{IEEE Trans. Cybern.}, vol.~52, no.~1, pp. 620--629, Jan. 2022, {doi}: 10.1109/\allowbreak{}TCYB.\allowbreak{}2020.\allowbreak{}2980963.

\bibitem{Tron_CSM_2016}
R.~Tron, J.~Thomas, G.~Loianno, K.~Daniilidis, and V.~Kumar, ``A distributed optimization framework for localization and formation control: Applications to vision-based measurements,'' \emph{IEEE Control Syst. Mag.}, vol.~36, no.~4, pp. 22--44, Aug. 2016, {doi}: 10.1109/\allowbreak{}MCS.\allowbreak{}2016.\allowbreak{}2558401.

\bibitem{ZhaoShiyu_CSM_2019}
S.~Zhao and D.~Zelazo, ``Bearing rigidity theory and its applications for control and estimation of network systems: Life beyond distance rigidity,'' \emph{IEEE Control Syst. Mag.}, vol.~39, no.~2, pp. 66--83, Apr. 2019, {doi}: 10.1109/\allowbreak{}MCS.\allowbreak{}2018.\allowbreak{}2888681.

\bibitem{Huang_TCYB_2024}
Y.~Huang, B.~Sun, Z.~Meng, and J.~Sun, ``Adaptive formation tracking control of multiple vertical takeoff and landing {UAVs} with bearing-only measurements,'' \emph{IEEE Trans. Cybern.}, vol.~54, no.~6, pp. 3491--3501, Jun. 2024, {doi}: 10.1109/\allowbreak{}TCYB.\allowbreak{}2023.\allowbreak{}3290726.

\bibitem{Zhaoshiyu_TAC_2016}
S.~Zhao and D.~Zelazo, ``Bearing rigidity and almost global bearing-only formation stabilization,'' \emph{IEEE Trans. Autom. Control}, vol.~61, no.~5, pp. 1255--1268, May 2016, {doi}: 10.1109/\allowbreak{}TAC.\allowbreak{}2015.\allowbreak{}2459191.

\bibitem{TrinhMukherjee_CDC_2017}
M.~H. Trinh, D.~Mukherjee, D.~Zelazo, and H.-S. Ahn, ``Finite-time bearing-only formation control,'' in \emph{Proc. IEEE 56th Annu. Conf. Decis. Control (CDC)}, Melbourne, Australia, Dec.~12--15, 2017, pp. 1578--1583, {doi}: 10.1109/\allowbreak{}CDC.\allowbreak{}2017.\allowbreak{}8263876.

\bibitem{TrinhZhaoSun_TAC_2019}
M.~H. Trinh, S.~Zhao, Z.~Sun, D.~Zelazo, B.~D.~O. Anderson, and H.-S. Ahn, ``Bearing-based formation control of a group of agents with leader-first follower structure,'' \emph{IEEE Trans. Autom. Control}, vol.~64, no.~2, pp. 598--613, Feb. 2019, {doi}: 10.1109/\allowbreak{}TAC.\allowbreak{}2018.\allowbreak{}2836022.

\bibitem{Tran_TCNS_2019}
Q.~V. Tran, M.~H. Trinh, D.~Zelazo, D.~Mukherjee, and H.-S. Ahn, ``Finite-time bearing-only formation control via distributed global orientation estimation,'' \emph{IEEE Trans. Control Netw. Syst.}, vol.~6, no.~2, pp. 702--712, Jun. 2019, {doi}: 10.1109/\allowbreak{}TCNS.\allowbreak{}2018.\allowbreak{}2873155.

\bibitem{ZhaoShiyu_TAC_2019}
S.~Zhao, Z.~Li, and Z.~Ding, ``Bearing-only formation tracking control of multiagent systems,'' \emph{IEEE Trans. Autom. Control}, vol.~64, no.~11, pp. 4541--4554, Nov. 2019, {doi}: 10.1109/\allowbreak{}TAC.\allowbreak{}2019.\allowbreak{}2903290.

\bibitem{Trinh_Auto_2021}
M.~H. Trinh, Q.~V. Tran, D.~V. Vu, P.~D. Nguyen, and H.-S. Ahn, ``Robust tracking control of bearing-constrained leader--follower formation,'' \emph{Automatica}, vol. 131, Sep. 2021, {Art.} no.~109733, doi: 10.1016/\allowbreak{}j.\allowbreak{}automatica.\allowbreak{}2021.\allowbreak{}109733.

\bibitem{Zhaojianing_LCSS_2021}
J.~Zhao, X.~Yu, X.~Li, and H.~Wang, ``Bearing-only formation tracking control of multi-agent systems with local reference frames and constant-velocity leaders,'' \emph{IEEE Control Syst. Lett.}, vol.~5, no.~1, pp. 1--6, Jan. 2021, {doi}: 10.1109/\allowbreak{}LCSYS.\allowbreak{}2020.\allowbreak{}2999972.

\bibitem{Garanayak_TCNS_2025}
C.~Garanayak and D.~Mukherjee, ``Formation control in agents' local coordinate frames for arbitrary initial attitudes,'' \emph{IEEE Trans. Control Netw. Syst.}, vol.~12, no.~1, pp. 993--1005, Mar. 2025, {doi}: 10.1109/\allowbreak{}TCNS.\allowbreak{}2024.\allowbreak{}3431416.

\bibitem{Schiano_ICRA_2017}
F.~Schiano and P.~Robuffo~Giordano, ``Bearing rigidity maintenance for formations of quadrotor {UAVs},'' in \emph{Proc. IEEE Int. Conf. Robot. Autom. (ICRA)}, Singapore, May~29--Jun.~3, 2017, pp. 1467--1474, {doi}: 10.1109/\allowbreak{}ICRA.\allowbreak{}2017.\allowbreak{}7989175.

\bibitem{Song_arxiv_2026}
\BIBentryALTinterwordspacing
Z.~Song, L.~Liu, and G.~Feng, ``Bearing-only formation tracking control for {Euler-Lagrange} multi-agent systems without inter-agent communication,'' {arXiv}:2609.29049, Sep. 2026. [Online]. Available: \url{https://arxiv.org/abs/2609.29049}
\BIBentrySTDinterwordspacing

\bibitem{Erskine_TRO_2024}
J.~Erskine, S.~Briot, I.~Fantoni, and A.~Chriette, ``Singularity analysis of rigid directed bearing graphs for quadrotor formations,'' \emph{IEEE Trans. Robot.}, vol.~40, pp. 139--157, 2024, {doi}: 10.1109/\allowbreak{}TRO.\allowbreak{}2023.\allowbreak{}3324198.

\bibitem{Presenza_LCSS_2025}
J.~F. Presenza, I.~Mas, J.~I. Alvarez-Hamelin, and J.~I. Giribet, ``Subframework-based bearing rigidity maintenance control in multirobot networks,'' \emph{IEEE Control Syst. Lett.}, vol.~9, pp. 1249--1254, 2025, {doi}: 10.1109/\allowbreak{}LCSYS.\allowbreak{}2025.\allowbreak{}3580768.

\bibitem{Saharsh_RAL_2026}
S.~Saharsh, V.~Talnikar, and P.~Jagtap, ``Rigid and dynamic formation tracking under sensing constraints,'' \emph{IEEE Robot. Autom. Lett.}, vol.~11, no.~9, pp. 10\,768--10\,775, Sep. 2026, {doi}: 10.1109/\allowbreak{}LRA.\allowbreak{}2026.\allowbreak{}3715024.

\bibitem{Song_LCSS_2024}
Z.~Song, M.~Xie, and H.~Huang, ``Bearing-only formation tracking control for multi-agent systems with time-varying velocity leaders,'' \emph{IEEE Control Syst. Lett.}, vol.~8, pp. 2027--2032, 2024, {doi}: 10.1109/\allowbreak{}LCSYS.\allowbreak{}2024.\allowbreak{}3434288.

\bibitem{Song_TIE_2026}
Z.~Song, H.~Huang, and G.~Feng, ``Bearing-only collision-free formation tracking control for multiagent systems: A safety-critical control approach,'' \emph{IEEE Trans. Ind. Electron.}, early access, Sep.~18, 2026, {doi}: 10.1109/\allowbreak{}TIE.\allowbreak{}2026.\allowbreak{}3730129.

\bibitem{ZhaoShiyu_Auto_2016}
S.~Zhao and D.~Zelazo, ``Localizability and distributed protocols for bearing-based network localization in arbitrary dimensions,'' \emph{Automatica}, vol.~69, pp. 334--341, Jul. 2016, {doi}: 10.1016/\allowbreak{}j.\allowbreak{}automatica.\allowbreak{}2016.\allowbreak{}03.\allowbreak{}010.

\bibitem{ZhaoShiyu_CDC_2017}
S.~Zhao, Z.~Sun, D.~Zelazo, M.-H. Trinh, and H.-S. Ahn, ``{Laman} graphs are generically bearing rigid in arbitrary dimensions,'' in \emph{Proc. IEEE 56th Annu. Conf. Decis. Control (CDC)}, Melbourne, Australia, Dec.~12--15, 2017, pp. 3356--3361, {doi}: 10.1109/\allowbreak{}CDC.\allowbreak{}2017.\allowbreak{}8264151.

\bibitem{Li_TCYB_2021}
X.~Li, C.~Wen, and C.~Chen, ``Adaptive formation control of networked robotic systems with bearing-only measurements,'' \emph{IEEE Trans. Cybern.}, vol.~51, no.~1, pp. 199--209, Jan. 2021, {doi}: 10.1109/\allowbreak{}TCYB.\allowbreak{}2020.\allowbreak{}2978981.

\bibitem{LiXiaolei_TCYB_2022}
X.~Li, C.~Wen, X.~Fang, and J.~Wang, ``Adaptive bearing-only formation tracking control for nonholonomic multiagent systems,'' \emph{IEEE Trans. Cybern.}, vol.~52, no.~8, pp. 7552--7562, Aug. 2022, {doi}: 10.1109/\allowbreak{}TCYB.\allowbreak{}2020.\allowbreak{}3042491.

\bibitem{Tron_CDC_2016}
R.~Tron, J.~Thomas, G.~Loianno, K.~Daniilidis, and V.~Kumar, ``Bearing-only formation control with auxiliary distance measurements, leaders, and collision avoidance,'' in \emph{Proc. IEEE 55th Conf. Decis. Control (CDC)}, Las Vegas, NV, USA, Dec.~12--14, 2016, pp. 1806--1813, {doi}: 10.1109/\allowbreak{}CDC.\allowbreak{}2016.\allowbreak{}7798527.

\bibitem{Khalil_nonlinear_2002}
H.~K. Khalil, \emph{Nonlinear Systems}, 3rd~ed.\hskip 1em plus 0.5em minus 0.4em\relax Upper Saddle River, NJ, USA: Prentice Hall, 2002.

\bibitem{Shevitz_TAC_1994}
D.~Shevitz and B.~Paden, ``Lyapunov stability theory of nonsmooth systems,'' \emph{IEEE Trans. Autom. Control}, vol.~39, no.~9, pp. 1910--1914, Sep. 1994, {doi}: 10.1109/\allowbreak{}9.\allowbreak{}317122.

\bibitem{Filippov_1988}
A.~F. Filippov, \emph{Differential Equations with Discontinuous Righthand Sides}, F.~M. Arscott, Ed.\hskip 1em plus 0.5em minus 0.4em\relax Dordrecht, The Netherlands: Kluwer Academic Publishers, 1988, {doi}: 10.1007/\allowbreak{}978-94-015-7793-9.

\end{thebibliography}

\end{document}